\documentclass[letterpaper,11pt]{article}

\usepackage[normalem]{ulem} 
\usepackage{StyleArticle_Epidemiology}
\usepackage{xeCJK} %for chinese

\title{Causal identification that leverages context}
\author{\normalsize Catharina Stoltenberg, Thomas S. Richardson, James M. Robins \& Mats J. Stensrud \\
\email{ \small }} 
\date{\small \today}
 
\begin{document}

\maketitle 

\begin{abstract}  
\noindent We develop causal identification theory that extends, unifies, and clarifies issues with existing results that are commonly used in practice. This theory is centered around a new exchangeability condition sufficient for identification under a large class of regimes, including natural treatment regimes. This exchangeability condition is strictly weaker than existing sufficient conditions. To evaluate the new condition, we introduce context-specific (CS) single-world intervention graphs (SWIGs), which extend conventional SWIGs by encoding knowledge about specific contexts, such as subpopulations or interventions. To fix ideas, we introduce a stylized example with treatment $A$, outcome $Y$, and unmeasured confounder $U$. This allows us to illustrate three contributions. First, we clarify a common misconception: regimes that depend on covariates, particularly natural treatments, are often said to require stronger exchangeability conditions than static regimes. We show that this is not generally true. Second, we disprove a commonly used identification result by showing that it relies on an insufficient condition. Third, we show that the new condition and CS SWIGs can establish identification in settings where conventional methods cannot. Although motivated by the new condition, CS SWIGs have broader applications. They can, for example, represent causal interactions, one-sided noncompliance in instrumental variable settings, and partial exchangeability.
\end{abstract}


\section{Introduction} 
We introduce new identification theory for causal effects under a large class of treatment regimes that are used in epidemiology, including those that depend on natural treatments \parencite{robins2004effects, richardson2013swigs, haneuse2013estimation, diaz2023lmtp}. The main result of the paper uses a new exchangeability condition to identify the distribution of a potential outcome under a regime from this class by the extended g-formula \parencite{robins2004effects}. This condition can be verified by graphical rules of $d$-separation in an extension of single-world intervention graphs (SWIGs) \parencite{richardson2013swigs}, which we call context-specific (CS) SWIGs. These graphs allow researchers to encode knowledge about specific contexts, such as particular subpopulations or interventions. 

To illustrate the contributions and some of their implications, we consider a natural treatment regime in a stylized example with treatment $A$, outcome $Y$, and unmeasured confounder $U$. This allows us to examine the common statement that exchangeability conditions for dynamic regimes are stronger than corresponding exchangeability conditions for static regimes \parencite{hernan2026whatif}. A related statement is that exchangeability conditions for regimes that depend on natural treatments are stronger than corresponding exchangeability conditions for regimes that do not \parencite{richardson2013swigs, young2014natural, diaz2023lmtp, sarvet2026natural}. While often a useful heuristic, we use the running example and the new condition to show that these statements are wrong in general. Second, we disprove the identification result in Theorem $31$ of \textcite{richardson2013swigs} by showing that it is based on an insufficient exchangeability condition. This result is commonly used and referenced in the causal inference literature \parencite{young2014natural, diaz2023lmtp, janvin2024causal,
sarvet2026natural, mcclean2026longitudinal, shahn2026structural}. Third, we show that the new exchangeability condition and CS SWIGs give identification in settings where conventional conditions fail. Thereby, the new results give epidemiologists a formal justification for their causal analysis, which can be applied to more settings than hitherto has been realized, and clarify subtle issues with existing approaches. 

CS SWIGs have applications beyond our main identification result. They can, for example, represent causal interaction, where the effect of one exposure depends on the value assigned to another exposure, a feature often regarded as difficult to represent graphically \parencite{weinberg2007can,nilsson2021directed,attia2022proposal}; one-sided noncompliance in an instrumental variable setting \parencite{sommer1991estimating, balke1997bounds, imbens2015causal};  and partial exchangeability \parencite{dahabreh2019generalizing, sarvet2020graphical}, where exchangeability holds under some interventions but not others. CS SWIGs can also encode context-specific independencies among factual variables, as considered by, for example, \textcite{tikka2019identifying} and \textcite{mokhtarian2022causal}, who encode such independencies in labeled DAGs. We use the running example to show that CS SWIGs extend these graphs by also encoding context-specific independencies involving potential variables that cannot be obtained from independencies among factual variables by consistency alone. 

The paper proceeds as follows. In Section 2, we present the running example. In Section 3, we present the new exchangeability condition and the main identification proof. In Section 4, we introduce the notion of zen, partially zen, and anti-zen regimes and use this classification to explain why exchangeability sufficient for identification under a natural treatment regime $g$ generally cannot be verified by $d$-separation in the (CS) SWIG representing $g$. In Section 5, we introduce CS SWIGs through a series of examples. Most technical arguments and proofs can be found in the supplementary material. 

\section{Running example}
\label{sec:running}

Consider patients with community-acquired pneumonia. Clinicians choose one of three oral antibiotic treatments $A \in \{1,2,3\}$, where $A=1$ is a beta-lactam, $A=2$ is a macrolide, and $A=3$ is a fluoroquinolone. Here, $A$ is the natural treatment, that is, the treatment that the patient takes in the absence of intervention. Let $Y \in \{0,1\}$ indicate good daily function after seven days and let $U \in \{0,1,2,3\}$ be an unmeasured contraindication type, where $U=0$ indicates no contraindication and $U=j$ indicates that treatment $j$ is contraindicated for $j \in \{1,2,3\}$. 

We consider a regime $g$ that assigns treatment $g[A]$ according to 
\begin{align}
\label{regime}
g[A] =
\begin{cases}
2 & \text{if } A = 1,\\
3 & \text{if } A = 2,\\
1 & \text{if } A = 3.
\end{cases}
\end{align}
This is a natural treatment regime because the treatment assigned under the regime, $g[A]$, is a function of the natural treatment $A$. In words, $g$ rotates the three antibiotic classes. Patients who would naturally take treatment $1$ are assigned treatment $2$, those who would naturally receive treatment $2$ are assigned treatment $3$, and those who would naturally receive treatment $3$ are assigned treatment $1$. Let $Y(g)$ denote the potential outcome under this regime and let $Y(a)$ denote the potential outcome under the static regime assigning treatment $a \in \{1,2,3\}$. The estimand of interest is $E[Y(g)]$.

The contraindication type $U$ is observed by the treating physician but is not recorded in the data available to the researchers. Suppose that the researchers know that physicians use the contraindication information in the following simple way. Patients with no contraindication, $U=0$, are eligible for all three treatments, and the final choice is driven by local prescribing practice. Patients with $U=1$ are given the macrolide, $A=2$; patients with $U=2$ are given the fluoroquinolone, $A=3$; and patients with $U=3$ are given the beta-lactam, $A=1$. 

This prescribing pattern can be summarized by the rules
\begin{align}
\label{contraassumption}
\begin{split}
&U = 1 \; \Rightarrow \; A = 2, \\
&U = 2 \; \Rightarrow \; A = 3, \\
&U = 3 \; \Rightarrow \; A = 1.
\end{split}
\end{align}
For patients who are naturally prescribed a beta-lactam or a macrolide, $A\in\{1,2\}$, a macrolide cannot be contraindicated, $U\neq2$. Otherwise, by the prescribing pattern in \eqref{contraassumption}, the natural antibiotic would have been the fluoroquinolone, $A=3$. The researchers further assume that a macrolide contraindication is the only contraindication type that affects the outcome under a macrolide. Thus, within the subpopulation $A\in\{1,2\}$, the outcome under a macrolide $Y(2)$ does not depend on $U$. The same reasoning applies to the corresponding subpopulations for the other two antibiotics. In particular, the researchers assume that
\begin{align}
\label{running:additional}
\begin{split}
U\indep Y(2) \mid A \in \{1, 2\}, \\
U\indep Y(3) \mid A \in \{2, 3\}, \\
U\indep Y(1) \mid A \in \{3, 1\}.
\end{split}
\end{align}
We refer to this assumption as \emph{context-specific} because each independence only needs to hold within a specific subpopulation. More generally, a context can be defined by a subpopulation, a restricted set of intervention values, or both. We formalize this notion of context in Appendix D.2.

\begin{figure}[t]
\centering

\tikzset{
  line width=0.8pt,
  every node/.style={font=\small},
  ell/.style={
    draw,
    ellipse,
    fill=white,
    inner sep=3pt,
    outer sep=0pt
  },
  swig vsplit={
    gap=5pt,
    inner line width right=0.3pt
  }
}

% ---------------------------------------------------------
% (a) DAG
% ---------------------------------------------------------
\begin{subfigure}[t]{0.31\textwidth}
\centering
\begin{tikzpicture}[>=Latex, scale=0.88, transform shape]
\useasboundingbox (-1.5,-1.2) rectangle (1.7,1.5);

\node[ell] (U) at (-1.1,1.2) {$U$};
\node[ell] (A) at (-1.1,0) {$A$};
\node[ell] (Y) at (1.3,0) {$Y$};

\draw[->] (U) -- (A);
\draw[->] (U) -- (Y);
\draw[->] (A) -- (Y);

\end{tikzpicture}
\vspace{-7mm}
\caption{DAG $\mathcal{G}_0$.}
\label{fig:graphs-DAG}
\end{subfigure}
\hfill
%
% ---------------------------------------------------------
% (b) Static SWIG
% ---------------------------------------------------------
\begin{subfigure}[t]{0.31\textwidth}
\centering
\begin{tikzpicture}[>=Latex, scale=0.88, transform shape]
\useasboundingbox (-1.5,-1.2) rectangle (1.7,1.5);

\node[ell] (U) at (-1.1,1.2) {$U$};

\node[
  shape=swig vsplit,
  draw,
  fill=white,
  inner sep=3pt,
  outer sep=0pt
] (A) at (-1.1,0) {
  \nodepart{left}{$A$}
  \nodepart{right}{$a$}
};

\node[ell] (Y) at (1.3,0) {$Y(a)$};

\draw[->] (U) -- (A.100);
\draw[->] (U) -- (Y);
\draw[->] (A) -- (Y);

\end{tikzpicture}
\vspace{-7mm}
\caption{SWIT $\mathcal{G}_0(a)$ for $a \in \{1,2,3\}$.}
\label{fig:graphs-static}
\end{subfigure}
\hfill
%
% ---------------------------------------------------------
% (c) Natural treatment SWIG
% ---------------------------------------------------------
\begin{subfigure}[t]{0.31\textwidth}
\centering
\begin{tikzpicture}[>=Latex, scale=0.88, transform shape]
\useasboundingbox (-1.5,-1.2) rectangle (1.7,1.5);

\node[ell] (U) at (-1.1,1.2) {$U$};

\node[
  shape=swig vsplit,
  draw,
  fill=white,
  inner sep=3pt,
  outer sep=0pt
] (A) at (-1.1,0) {
  \nodepart{left}{$A$}
  \nodepart{right}{$g[A]$}
};

\node[ell] (Y) at (1.3,0) {$Y(g)$};

\draw[->] (U) -- (A.140);
\draw[->] (U) -- (Y);
\draw[->] (A) -- (Y);

% Natural treatment determines regime treatment
\draw[->]
  ([xshift=-14pt]A.south)
  to[out=-65,in=-115]
  ([xshift=8pt]A.south);

\end{tikzpicture}
\vspace{-7mm}
\caption{SWIG $\mathcal{G}_0(g)$ for $g$ in \eqref{regime}.}
\label{fig:graphs-natural}
\end{subfigure}

\caption{
Graphical representation of the running example.
}
\label{fig:graphs}

\end{figure}
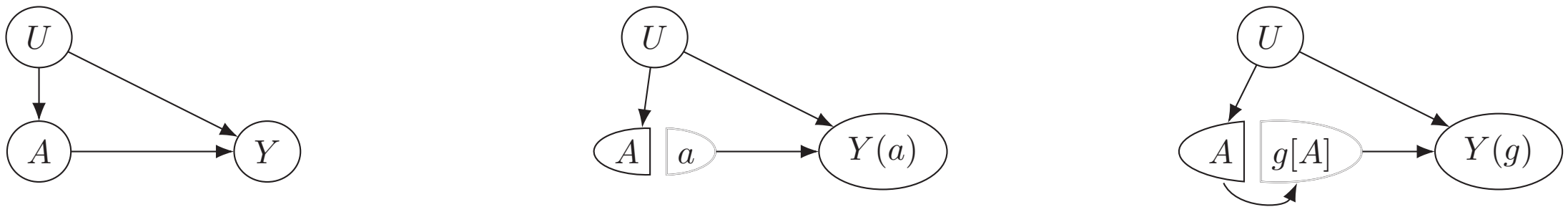

Suppose that the factual variables $(U,A,Y)$ follow a causal model called the finest fully randomized causally interpretable structured tree graph (FFRCISTG) model with respect to the directed acyclic graph (DAG) $\mathcal{G}_0$ in \autoref{fig:graphs-DAG} \parencite{robins1986gformula, richardson2013swigs}. The single-world intervention template (SWIT) $\mathcal{G}_0(a)$ resulting from intervening to set $A$ to $a$ in $\mathcal{G}_0$ for $a \in \{1,2,3\}$ is shown in \autoref{fig:graphs-static} \parencite{richardson2013swigs}. It is called a template because it represents a collection of SWIGs, one for each static regime $a \in \{1,2,3\}$. For a specific $a \in \{1,2,3\}$, we obtain the corresponding SWIG $\mathcal{G}_0(a)$. The SWIG $\mathcal{G}_0(g)$ resulting from intervening according to the natural treatment regime $g$ in \eqref{regime} is shown in \autoref{fig:graphs-natural}. The arrow from $A$ to $g[A]$ indicates that the regime treatment $g[A]$ is a function of the natural treatment $A$ under $g$.

The additional dependence represented by the arrow from $A$ to $g[A]$ in $\mathcal{G}_0(g)$ may give the impression that identification under $g$ requires stronger exchangeability conditions compared to identification under a static regime \parencite[p. 264]{hernan2026whatif}. Our running example demonstrates that this is not generally the case. In Appendix A, we specify a full data-generating process for this example under which conventional exchangeability fails, that is, $A \not\!\perp\!\!\!\perp Y(a)$ for all $a\in\{1,2,3\}$, and $E[Y(a)]$ is not identified for any $a \in \{1,2,3\}$. In contrast, $E[Y(g)]$ is identified by the CS exchangeability condition introduced in the next section, which holds under the data-generating process. Further explanation for this is given in \autoref{sec:whynotswigs}, where we use the notion of anti-zen regimes to explain why a SWIG representing a natural treatment regime generally cannot be used to verify exchangeability sufficient for identification under that regime. 

\section{CS exchangeability}
\label{sec:ex}

Let $A$ and $Y$ be discrete random variables representing the natural treatment and the outcome, taking values in $\mathcal{A}$ and $\mathcal{Y}$, respectively. In our running example, $\mathcal{A}=\{1,2,3\}$. Let $g:\mathcal{A}\rightarrow\mathcal{A}$ be a function specifying a natural treatment regime that assigns treatment $g[A]$ as a function of $A$. A static regime is a special case with $g[A]=a^\star$ for some $a^\star\in\mathcal{A}$. We use $Y(g)$ and $Y\left(g[A]\right)$ interchangeably to denote the potential outcome under $g$. Let $g(\mathcal{A})=\{g[a]:a\in\mathcal{A}\}$ denote the set of treatment values assigned by $g$. In our running example, $g(\mathcal{A})$ is $\{1,2,3\}$. 

\begin{figure}[h]
\centering

\tikzset{
  line width=0.8pt,
  every node/.style={font=\small}
}

\begin{tikzpicture}[>=Latex, x=1cm, y=1cm]

% ---------------------------------------------------------
% Sets
% ---------------------------------------------------------

% Natural treatment space
\draw (0,0) ellipse (2.6cm and 1.05cm);

% Regime treatment space
\draw (6.5,0) ellipse (2.25cm and 0.90cm);

\node at (0,1.35) {$\mathcal{A}$};
\node at (6.5,1.20) {$g(\mathcal{A})$};

% ---------------------------------------------------------
% Natural treatment values mapped to a
% ---------------------------------------------------------

% Shaded region representing {a' in A : g(a') = a}
\fill[blue!15] (-0.75,-0.20) ellipse (0.95cm and 0.42cm);

% Representative natural treatment value a'
\node at (-0.75,-0.20) {$a'$};

% ---------------------------------------------------------
% Regime treatment value a
% ---------------------------------------------------------

\fill[red!15] (6.5,-0.15) circle (0.10);

\node[above=2pt] at (6.5,-0.15) {$a$};

% ---------------------------------------------------------
% Mapping under g
% ---------------------------------------------------------

\draw[->]
  (-0.25,-0.12)
  to[out=15,in=165]
  node[midway, above=3pt] {$g$}
  (6.37,-0.12);

\end{tikzpicture}

\caption{
Illustration of the set $T_g(a)$ for a given $a \in g(\mathcal{A})$. The blue region represents the values $a' \in \mathcal{A}$ that are mapped to $a$ under $g$, while the red point represents $a$ itself. Together, the blue region and the red point constitute $T_g(a)$. Note that $g: \mathcal{A} \rightarrow \mathcal{A}$ so $g(\mathcal{A})$ is a subset of $\mathcal{A}$.
}
\label{fig:Tg-illustration}

\end{figure}
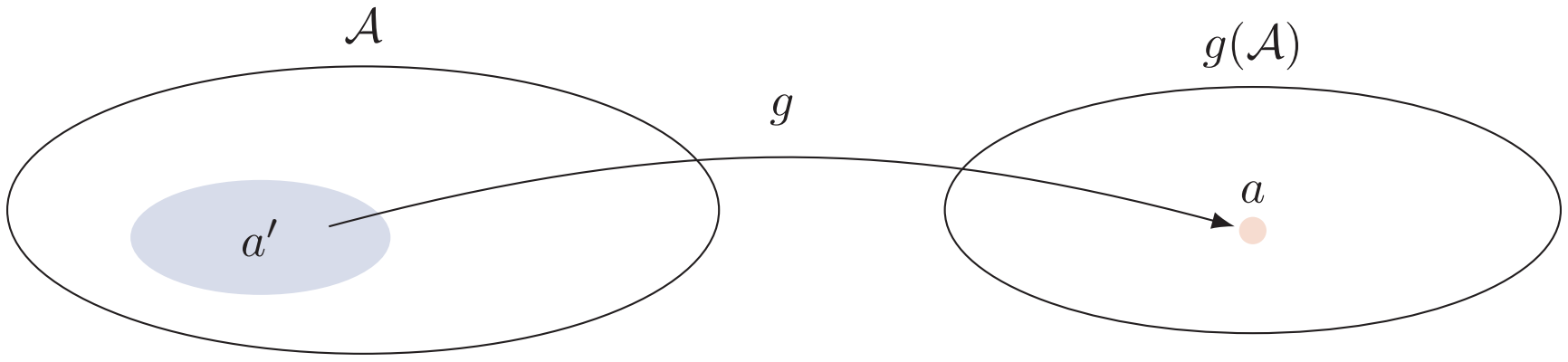

For each $a\in g(\mathcal{A})$, define the set $T_g(a)$ that contains the regime treatment value $a$, together with all natural treatment values for which the regime assigns $a$, 
\begin{align}
T_g(a)
=
\{a\}\cup\{a'\in\mathcal{A}:g[a']=a\} \qquad
\text{for all }a\in \mathcal{A}. 
\label{eq:Tg}
\end{align}
This set is illustrated in \autoref{fig:Tg-illustration}. For the regime $g$ in our running example, we have $T_g(2) = \{1, 2\}$, $T_g(3) = \{2, 3\}$, and $T_g(1) = \{3, 1\},$ so the context-specific assumption \eqref{running:additional} can be rewritten as 
\begin{align}
\label{running:additional:re}
U  \indep  Y(a)  \mid  A \in T_g(a) \qquad \text{for all } a \in \{1,2,3\}.
\end{align}
We say that $g$ satisfies {\em CS exchangeability} if
\begin{align}
\mathds{1}\{A=a\}
\indep
Y(a)
\mid
A\in T_g(a)
\qquad
\text{for all }a\in g(\mathcal{A}).
\label{eq:contextual-exch}
\end{align}
The condition states that, for each $a \in g(\mathcal{A})$, among individuals whose natural treatment belongs to $T_g(a)$, namely those who would take $a$ naturally (in an observational setting) and those who would be assigned $a$ under $g$, the outcome under treatment $a$ is exchangeable between those who naturally receive $a$ and those who do not. The condition is context-specific because, for each $a \in g(\mathcal{A})$, the independence is only required to hold within the subpopulation $\{A \in T_g(a)\}$.

CS exchangeability \eqref{eq:contextual-exch} is implied by conventional exchangeability,
\begin{align}
A\indep Y(a)
\qquad
\text{for all }a\in g(\mathcal{A}).
\label{eq:conventional-exch}
\end{align}
The difference is that conventional exchangeability requires $Y(a)$ to be independent of the natural treatment $A$ in the full population for each $a \in g(\mathcal{A})$. CS exchangeability only requires exchangeability between those who naturally receive $a$ and those who do not, within the subpopulation $A\in T_g(a)$ for each $a \in g(\mathcal{A})$. Thus, CS exchangeability can hold even when conventional exchangeability fails. 

\noindent Assume that consistency,
\begin{align}
\label{ass:con}
\begin{split}
&g[A] = a \; \Rightarrow \; Y\left( g[A] \right) = Y(a) \qquad \text{almost surely for all } a \in g(\mathcal{A}), \\
&A = a \; \Rightarrow \; Y(a) = Y \qquad \text{almost surely for all } a \in \mathcal{A},
\end{split}
\end{align}
positivity,
\begin{align}
\label{ass:pos}
P(A=a) > 0 
\quad\Rightarrow\quad
P\Bigl(A=g[a] \Bigr)>0
\qquad
\text{for all }a\in\mathcal{A},
\end{align}
and CS exchangeability \eqref{eq:contextual-exch} hold. 
Then the distribution of $Y(g)$ under an arbitrary natural treatment regime $g$ is identified by the extended g-formula 
\parencite{robins2004effects},
\begin{align}
\label{eq:contextual-gformula}
P\bigl(Y(g)=y\bigr)
=
\sum_{a\in\mathcal{A}}
P\Bigl(Y=y\mid A=g[a]\Bigr)P(A=a) \qquad \text{for all } y \in \mathcal{Y}.
\end{align}
In particular, the expected outcome $E[Y(g)]$ is identified by
\begin{align}
\label{eq:contextual-gformula:e}
E\bigl[Y(g)\bigr] = \sum_{a\in \mathcal{A} } E\Bigl[ Y\mid A=g\left[a \right] \Bigr] P(A=a). 
\end{align}
The proof is given in Appendix C.1. In Appendix C.2, we extend the result to include covariates. A direction for future work is to extend the result to longitudinal settings and stochastic regimes. In Appendix B, we relate CS exchangeability to existing conditions in the causal inference literature \parencite{robins2010alternative, haneuse2013estimation, richardson2013swigs, sarvet2026natural}. In particular, we show that CS exchangeability \eqref{eq:contextual-exch} is implied by existing sufficient conditions for natural treatment regimes and that it includes the Minimal Counterfactual Model (MCM) exchangeability condition for static regimes \parencite{robins2010alternative} as a special case. We also use the running example to show that the exchangeability condition in Theorem $31$ of \textcite{richardson2013swigs} is insufficient for identification of natural treatment regimes. This result is commonly used and referenced in the causal inference literature \parencite{young2014natural,diaz2023lmtp,janvin2024causal,
sarvet2026natural,mcclean2026longitudinal,shahn2026structural}.

In Appendix A, we show that consistency \eqref{ass:con}, positivity \eqref{ass:pos}, and CS exchangeability \eqref{eq:contextual-exch} hold under the data-generating process used to specify the running example. We therefore conclude that, under this data-generating process, $E\left[Y(g)\right]$ is identified by the extended $g$-formula \eqref{eq:contextual-gformula:e} under the natural treatment regime $g$ in \eqref{regime}, even though $E\left[Y(a)\right]$ is not identified for any $a \in \{1,2,3\}$. 

\section{Zen, anti-zen, and partially zen regimes}
\label{sec:trivial} 

We now use the notion of zen regimes to clarify some aspects of identification under natural treatment regimes. We say that a regime $g$ is \emph{zen} if every $a\in\mathcal{A}$ is a fixed point of $g$, that is, if $g[a] = a$ for all $a \in \mathcal{A}$. The zen regime leaves the natural treatment undisturbed; each individual receives the same treatment that the individual would have received naturally. A regime is \emph{anti-zen} if it has no fixed points, and \emph{partially zen} if some, but not all, $a \in \mathcal{A}$ are fixed points of $g$. 

\subsection{CS exchangeability reflects trivial identification under the zen regime}

Under the zen regime, $P(Y(g) = y)$ is identified by consistency \eqref{ass:con} alone,
\begin{align*}
P(Y(g) = y)
=
P(Y\left(g[A]\right) = y)
=
P(Y(A) = y)
=
P(Y = y) \qquad \text{for all } y \in \mathcal{Y}.
\end{align*}
No exchangeability or positivity condition is needed. It also holds that
\begin{align*}
T_g(a)
&=
\{a\}\cup
\{a'\in\mathcal{A}:g[a']=a\}
=
\{a\}
\qquad
\text{for all } a\in g(\mathcal{A}).
\end{align*}
Thus, for all $a\in g(\mathcal{A})$, it holds that $A\in T_g(a)$ if and only if $A=a$, and CS exchangeability \eqref{eq:contextual-exch} holds trivially. This demonstrates a feature of CS exchangeability: the condition reflects that under the zen regime, $P(Y(g) = y)$ is trivially identified for all $y \in \mathcal{Y}$ by consistency alone, regardless of any confounding structure.

\subsection{The running example is anti-zen and identification is non-trivial}
\label{sec:nontrivial}

The regime in the running example is anti-zen: treatment $1$ is changed to $2$, treatment $2$ to $3$, and treatment $3$ to $1$. Thus, under this regime, no individual receives the treatment that they would have received naturally. This classification matters for the interpretation of the identification results in our running example. As under the zen regime, $E[Y(g)]$ is identified even though 
no static intervention mean is identified. Unlike under the zen regime, however, identification is non-trivial. Indeed, a static regime is `more zen' than this regime, and identification follows because the regime matches the available CS exchangeability condition \eqref{eq:contextual-exch}.

\subsection{Why the SWIG for a natural treatment regime generally cannot be used to verify exchangeability under that regime}
\label{sec:whynotswigs}

This classification can also be used to explain why a SWIG $\mathcal{G}(g)$ representing a natural treatment regime $g$ generally cannot be used, at least not directly, to verify exchangeability sufficient for identification under $g$. Observe, for example, that although CS exchangeability \eqref{eq:contextual-exch} and conventional exchangeability \eqref{eq:conventional-exch} are sufficient for identification under $g$, the conditions themselves are stated in terms of potential outcomes $Y(a)$ under static regimes $a\in g(\mathcal{A})$. These variables are not represented in the SWIG $\mathcal{G}(g)$ that represents the `world’ under $g$. Anti-zen regimes give some insight into this. If $g$ is anti-zen, it changes treatment for everyone, so no individual would receive under $g$ the treatment they would receive naturally. The SWIG $\mathcal{G}(g)$ describes the target world, that is, the potential outcome distribution under $g$, but not the observed outcome distribution needed for identification. For static and dynamic regimes not dependent on natural treatments, however, a single SWIG accomplishes the twin objectives of representing the target world and providing a formal procedure for evaluating conditional independencies sufficient for identification of the target parameter. The same reasoning applies to CS SWIGs.

\section{Some applications of CS SWIGs} 
\label{sec:csg}

We now introduce CS SWITs through a series of examples. A formal definition is given in the appendix. CS SWITs extend SWITs by representing a family of joint distributions of potential variables under different interventions within a specified context. A context is defined by a subset of intervention values, an event specifying a subpopulation, or both. We refer to a directed acyclic template as a CS SWIT if the family obeys the \emph{CS SWIG ordered local Markov property}. In words, this property states that the conditional distribution of each variable, given its predecessors with the context variables among them set to their specified values, depends only on the values of its parents that are not already specified by the context. The context variables are the variables used to specify the event defining the context. Importantly, we show that this defining property implies a restricted version of the global Markov property, referred to as the \emph{CS global Markov property}. This allows us to use $d$-separation, with all context variables included in the conditioning set, to verify conditional independencies within the context. If the context is defined solely by a subset of intervention values, there are no context variables, and the CS global Markov property reduces to the conventional global Markov property. We give additional examples in Appendix E, including one-sided noncompliance in instrumental variable settings. 

\subsection{Partial exchangeability}
\label{sec:partial}

CS SWIGs are useful when exchangeability holds under some interventions but not others. We illustrate this using an example from \textcite{sarvet2020graphical}, who represented this type of partial exchangeability by removing an arrow from a SWIG. The theoretical results in Appendix D give a formal justification for this construction. 

\begin{figure}[t]
\centering

\tikzset{
  line width=0.8pt,
  every node/.style={font=\small},
  ell/.style={
    draw,
    ellipse,
    fill=white,
    inner sep=3pt,
    outer sep=0pt
  },
  swig vsplit={
    gap=5pt,
    inner line width right=0.3pt
  }
}

%%%%%%%%%%%%%%%%%%%%%%%%%%%%%%%%%%%%%%%%%%%%%%%%%%%%%%%%%%%%
%% (a) DAG G
%%%%%%%%%%%%%%%%%%%%%%%%%%%%%%%%%%%%%%%%%%%%%%%%%%%%%%%%%%%%

\begin{subfigure}[t]{0.31\textwidth}
\centering
\begin{tikzpicture}[>=Latex, scale=0.88, transform shape]
\useasboundingbox (-1.5,-1.2) rectangle (1.7,1.5);

\node[ell] (U) at (-1.1,1.2) {$U$};
\node[ell] (A) at (-1.1,0) {$A$};
\node[ell] (Y) at (1.3,0) {$Y$};

\draw[->] (U) -- (A);
\draw[->] (U) -- (Y);
\draw[->] (A) -- (Y);

\end{tikzpicture}

\vspace{-7mm}
\caption{DAG $\mathcal{G}$.}
\label{partial:DAG}
\end{subfigure}
\hfill
%
%%%%%%%%%%%%%%%%%%%%%%%%%%%%%%%%%%%%%%%%%%%%%%%%%%%%%%%%%%%%
%% (b) Classical SWIG G(a)
%%%%%%%%%%%%%%%%%%%%%%%%%%%%%%%%%%%%%%%%%%%%%%%%%%%%%%%%%%%%
%
\begin{subfigure}[t]{0.31\textwidth}
\centering
\begin{tikzpicture}[>=Latex, scale=0.88, transform shape]
\useasboundingbox (-1.5,-1.2) rectangle (1.7,1.5);

\node[ell] (U) at (-1.1,1.2) {$U$};

\node[
  shape=swig vsplit,
  draw,
  fill=white,
  inner sep=3pt,
  outer sep=0pt
] (A) at (-1.1,0) {
  \nodepart{left}{$A$}
  \nodepart{right}{$a$}
};

\node[ell] (Y) at (1.3,0) {$Y(a)$};

\draw[->] (U) -- (A.100);
\draw[->] (U) -- (Y);
\draw[->] (A) -- (Y);

\end{tikzpicture}

\vspace{-7mm}
\caption{SWIT $\mathcal{G}(a)$ for $a \in \{0,1\}$.}
\label{partial:SWIG}
\end{subfigure}
\hfill
%
%%%%%%%%%%%%%%%%%%%%%%%%%%%%%%%%%%%%%%%%%%%%%%%%%%%%%%%%%%%%
%% (c) Context-specific SWIG G*(0)
%%%%%%%%%%%%%%%%%%%%%%%%%%%%%%%%%%%%%%%%%%%%%%%%%%%%%%%%%%%%
%
\begin{subfigure}[t]{0.31\textwidth}
\centering
\begin{tikzpicture}[>=Latex, scale=0.88, transform shape]
\useasboundingbox (-1.5,-1.2) rectangle (1.7,1.5);

\node[ell] (U) at (-1.1,1.2) {$U$};

\node[
  shape=swig vsplit,
  draw,
  fill=white,
  inner sep=3pt,
  outer sep=0pt
] (A) at (-1.1,0) {
  \nodepart{left}{$A$}
  \nodepart{right}{$0$}
};

\node[ell] (Y) at (1.3,0) {$Y(0)$};

\draw[->] (U) -- (A.100);
\draw[->] (A) -- (Y);

\end{tikzpicture}

\vspace{-7mm}
\caption{CS SWIG $\mathcal{G}^\star(0)$.}
\label{partial:SWIG0}
\end{subfigure}

\caption{
Graphical representation of partial exchangeability.
}
\label{fig:partial-exchangeability}
\end{figure}
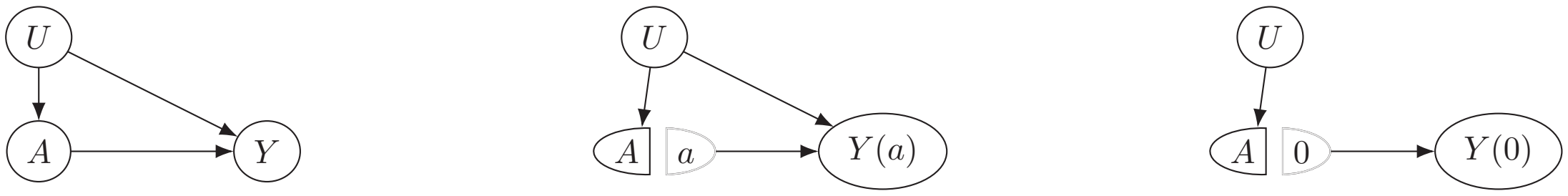

Consider a hypothetical randomized trial in which adults with acute uncomplicated appendicitis are randomized to appendectomy or antibiotics. Let $A\in\{0,1\}$ denote the treatment received, where $A=0$ denotes antibiotics and $A=1$ denotes surgery. Let $Y$ indicate complications after 30 days, and let $U$ be an unmeasured indicator of genetic susceptibility to malignant hyperthermia. Some individuals do not adhere to their assigned treatment. In particular, individuals who are susceptible to malignant hyperthermia may choose antibiotics even when assigned to surgery. Assume that $\mathcal{G}$ in \autoref{partial:DAG} specifies the causal model. The SWIT $\mathcal{G}(a)$ resulting from intervening to set $A$ to $a$ in $\mathcal{G}$ for $a \in \{0,1\}$ is shown in \autoref{partial:SWIG}. 

Under the intervention assigning antibiotics, the researchers assume that susceptibility to malignant hyperthermia does not affect the outcome, 
\begin{align}
    \label{part:csi}
    U \indep Y(0).
\end{align}
This is a context-specific assumption because it is only assumed to hold under the intervention assigning antibiotics. The conventional SWIT $\mathcal{G}(a)$ for $a \in \{0,1\}$ does not encode this information. 

To represent it, we remove the arrow $U \rightarrow Y(0)$ from $\mathcal{G}(0)$. Under the FFRCISTG model with respect to $\mathcal{G}$ and \eqref{part:csi}, it holds that the resulting graph $\mathcal{G}^\star(0)$ in \autoref{partial:SWIG0} is a CS SWIG with context defined by the intervention value $a = 0$. In $\mathcal{G}^\star(0)$, $A$ and $Y(0)$ are $d$-separated, which, by the global Markov property, implies $A \indep Y(0)$. Thus, exchangeability holds under the intervention assigning antibiotics, even though it need not hold under the intervention assigning surgery. This is referred to as partial exchangeability \parencite{dahabreh2019generalizing, sarvet2020graphical}.

Assume positivity, $0 < P(A = 1) <1$. Then $\mathcal{G}^\star(0)$ can be used to identify the average treatment effect in the treated (ATT). It holds that

\begin{align*}
    E \left[Y(1) \mid A = 1 \right] - E\left[ Y(0) \mid A = 1 \right] =  \; &E \left[Y \mid A = 1 \right] - E\left[ Y(0) \mid A = 1 \right] \\
    = \; &E \left[Y \mid A = 1 \right] - E\left[ Y(0) \mid A = 0 \right] \\
    = \; &E \left[Y \mid A = 1 \right] - E\left[ Y \mid A = 0 \right], 
\end{align*}
where the first equality holds by consistency \eqref{ass:con}, the second holds by partial exchangeability $A \indep Y(0)$ verified by $d$-separation in $\mathcal{G}^\star(0)$, and the third by consistency \eqref{ass:con}. 

\subsection{Graphical representation of causal interaction}
\label{sec:interaction}

CS SWITs can also be used to represent causal interaction in which the effect of one exposure is absent under a given value of another exposure, a feature often considered difficult to represent graphically \parencite{weinberg2007can,nilsson2021directed,attia2022proposal}. We use a vaccination setting described in \textcite{stensrud2023identification} to illustrate this. 

Let $A \in \{0,1\}$ denote vaccination status, where $A = 1$ indicates receiving the vaccine and $A = 0$ indicates placebo or other control. Let $E\in \{0,1\}$ indicate exposure to an infectious agent, and $Y \in \{0,1\}$ indicate infection. Suppose that only individuals who were exposed to the infectious agent can become infected. Pure interaction for $A$ with respect to $E$ has been defined by \textcite{vanderweele2007identification,vanderweele2008empirical} as
\begin{align}
Y(1,0)\overset{d}{=}Y(0,0) \quad \text{and} \quad
Y(1,1)\not\!\overset{d}{=}Y(0,1).
\label{eq:pure-interaction}
\end{align}
Here, $\overset{d}{=}$ denotes equality in distribution, and $Y(a,e)$ is the potential outcome when vaccination status is set to $a\in\{0,1\}$, and exposure to the infectious agent is set to $e\in\{0,1\}$. This is a context-specific causal statement: the distribution of infection when exposure to the infectious agent is set to $0$ does not depend on vaccination status, but can depend on it when exposure is set to $1$.

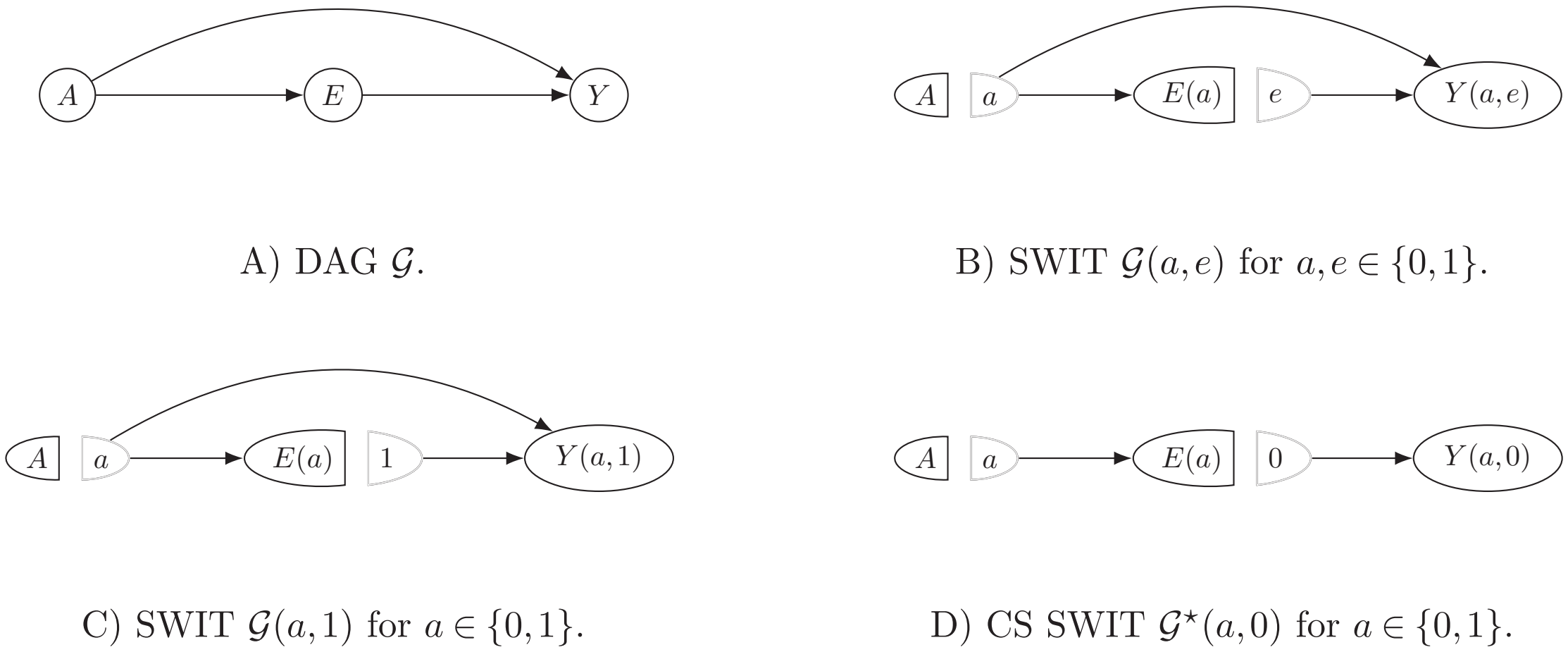
\begin{figure}[h]
\centering
\tikzset{
  line width=0.8pt,
  every node/.style={font=\small},
  ell/.style={draw, ellipse, fill=white, inner sep=3pt},
  rect/.style={draw, rectangle, fill=white, inner sep=3pt},
  swig vsplit={gap=8pt, inner line width right=0.3pt}
}

%%%%%%%%%%%%%%%%%%%%%%%%%%%%%%%%%%%%%%%%%%%%%%%%%%%%%%%%%%%%
%% Row 1
%%%%%%%%%%%%%%%%%%%%%%%%%%%%%%%%%%%%%%%%%%%%%%%%%%%%%%%%%%%%

%%%%%%%%%%%%%%%%%%%%%%%%%%%%%%%%%%%%%%%%%%%%%%%%%%%%%%%%%%%%
%% (a) DAG G
%%%%%%%%%%%%%%%%%%%%%%%%%%%%%%%%%%%%%%%%%%%%%%%%%%%%%%%%%%%%
\begin{subfigure}[t]{0.45\textwidth}
\centering
\begin{tikzpicture}[>=Latex, scale=0.78, transform shape]
\useasboundingbox (-3.0,-1.5) rectangle (3.0,1.5);

\node[ell] (A1) at (-3.2,0) {$A$};
\node[ell] (A2) at (0,0) {$E$};
\node[ell] (Y)  at (3.2,0) {$Y$};

\draw[->] (A1) -- (A2);
\draw[->] (A2) -- (Y);
\draw[->] (A1) to[bend left=30] (Y);

\end{tikzpicture}

\caption{DAG $\mathcal{G}$.}
\label{fig:interaction-DAG}
\end{subfigure}
\hspace{0.04\textwidth}
%
%%%%%%%%%%%%%%%%%%%%%%%%%%%%%%%%%%%%%%%%%%%%%%%%%%%%%%%%%%%%
%% (b) SWIT G(a1,a2)
%%%%%%%%%%%%%%%%%%%%%%%%%%%%%%%%%%%%%%%%%%%%%%%%%%%%%%%%%%%%
%
\begin{subfigure}[t]{0.45\textwidth}
\centering
\begin{tikzpicture}[>=Latex, scale=0.78, transform shape]
\useasboundingbox (-3.0,-1.5) rectangle (3.0,1.5);

\node[shape=swig vsplit] (A1) at (-3.2,0)
{\nodepart{left}{$A$}\nodepart{right}{$a$}};

\node[shape=swig vsplit] (A2) at (0,0)
{\nodepart{left}{$E(a)$}\nodepart{right}{$e$}};

\node[ell] (Y) at (3.2,0) {$Y(a,e)$};

\draw[->] (A1) -- (A2);
\draw[->] (A2) -- (Y);
\draw[->] (A1) to[bend left=30] (Y);

\end{tikzpicture}

\caption{SWIT $\mathcal{G}(a,e)$ for $a, e \in \{0,1\}$.}
\label{fig:interaction-classical}
\end{subfigure}

\vspace{0.4cm}

%%%%%%%%%%%%%%%%%%%%%%%%%%%%%%%%%%%%%%%%%%%%%%%%%%%%%%%%%%%%
%% Row 2
%%%%%%%%%%%%%%%%%%%%%%%%%%%%%%%%%%%%%%%%%%%%%%%%%%%%%%%%%%%%

%%%%%%%%%%%%%%%%%%%%%%%%%%%%%%%%%%%%%%%%%%%%%%%%%%%%%%%%%%%%
%% (c) SWIT for A2 = 1
%%%%%%%%%%%%%%%%%%%%%%%%%%%%%%%%%%%%%%%%%%%%%%%%%%%%%%%%%%%%
\begin{subfigure}[t]{0.45\textwidth}
\centering
\begin{tikzpicture}[>=Latex, scale=0.78, transform shape]
\useasboundingbox (-3.0,-1.5) rectangle (3.0,1.5);

\node[shape=swig vsplit] (A1) at (-3.2,0)
{\nodepart{left}{$A$}\nodepart{right}{$a$}};

\node[shape=swig vsplit] (A2) at (0,0)
{\nodepart{left}{$E(a)$}\nodepart{right}{$1$}};

\node[ell] (Y) at (3.2,0) {$Y(a,1)$};

\draw[->] (A1) -- (A2);
\draw[->] (A2) -- (Y);
\draw[->] (A1) to[bend left=30] (Y);

\end{tikzpicture}

\caption{SWIT $\mathcal{G}(a,1)$ for $a \in \{0,1\}$.}
\label{fig:interaction-E2-1}
\end{subfigure}
\hspace{0.04\textwidth}
% 
%%%%%%%%%%%%%%%%%%%%%%%%%%%%%%%%%%%%%%%%%%%%%%%%%%%%%%%%%%%%
%% (d) Context-specific SWIT for A2 = 0
%%%%%%%%%%%%%%%%%%%%%%%%%%%%%%%%%%%%%%%%%%%%%%%%%%%%%%%%%%%%
% 
\begin{subfigure}[t]{0.45\textwidth}
\centering
\begin{tikzpicture}[>=Latex, scale=0.78, transform shape]
\useasboundingbox (-3.0,-1.5) rectangle (3.0,1.5);

\node[shape=swig vsplit] (A1) at (-3.2,0)
{\nodepart{left}{$A$}\nodepart{right}{$a$}};

\node[shape=swig vsplit] (A2) at (0,0)
{\nodepart{left}{$E(a)$}\nodepart{right}{$0$}};

\node[ell] (Y) at (3.2,0) {$Y(a,0)$};

\draw[->] (A1) -- (A2);
\draw[->] (A2) -- (Y);

\end{tikzpicture}

\caption{CS SWIT $\mathcal{G}^\star(a,0)$ for $a \in \{0,1\}$.}
\label{fig:interaction-E2-0}
\end{subfigure}

\caption{
Graphical representation of interaction.}
\label{fig:interaction-swigs}
\end{figure}

Suppose that $\mathcal{G}$ in \autoref{fig:interaction-DAG} specifies the causal model. The SWIT $\mathcal{G}(a,e)$ resulting from intervening to set $A$ to $a$ and $E(a)$ to $e$ for $a, e \in \{0,1\}$ in $\mathcal{G}$ is shown in \autoref{fig:interaction-classical}. The arrow $a \rightarrow Y(a,e)$ allows the distribution of $Y(a, e)$ to depend on $a$ for either value of $e$. Thus, $\mathcal{G}(a,e)$ for $a, e \in \{0,1\}$ does not encode the equality in \eqref{eq:pure-interaction}.

To encode the interaction, we consider the two values of $e \in \{0,1\}$ separately. For $e = 1,$ the arrow $a\rightarrow Y(a,1)$ for all $a \in \{0,1\}$ is retained, as shown in \autoref{fig:interaction-E2-1}, allowing for the inequality in \eqref{eq:pure-interaction}. For $e = 0$, the arrow $a\rightarrow Y(a,0)$ for both $a \in \{0,1\}$ is removed to encode the equality in \eqref{eq:pure-interaction}. Under the FFRCISTG model with respect to $\mathcal{G}$ and \eqref{eq:pure-interaction}, it holds that the resulting template $\mathcal{G}^\star(a,0)$ for $a \in \{0,1\}$, shown in \autoref{fig:interaction-E2-0}, is a CS SWIT with context defined by the subset of intervention values $\{(0, 0), (1, 0)\}$. The CS SWIT $\mathcal{G}^\star(a,0)$ for $a \in \{0,1\}$ encodes the equality in \eqref{eq:pure-interaction}. 

\subsection{CS SWITs establish identification in our running example} 
\label{sec:runninggraph}

CS exchangeability \eqref{eq:contextual-exch} cannot be verified by $d$-separation in any of the causal graphs in \autoref{fig:graphs}. Neither the DAG $\mathcal{G}_0$ nor the regime SWIG $\mathcal{G}_0(g)$ represents the potential outcomes $Y(a)$ for $a\in\{1,2,3\}$ that appear in this condition. The SWIG $\mathcal{G}_0(a)$ represents $Y(a)$, but $A$ and $Y(a)$ are only $d$-separated given the unmeasured $U$.

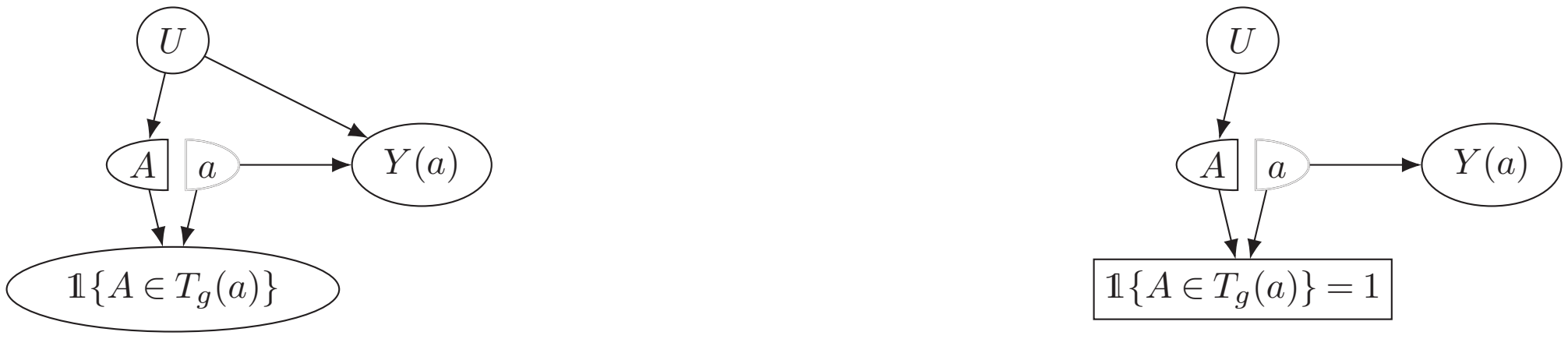
\begin{figure}[t]
\centering

\tikzset{
  line width=0.8pt,
  every node/.style={font=\small},
  ell/.style={
    draw,
    ellipse,
    fill=white,
    inner sep=3pt,
    outer sep=0pt
  },
  swig vsplit={
    gap=5pt,
    inner line width right=0.3pt
  }
}

% ---------------------------------------------------------
% (a) Augmented SWIT
% ---------------------------------------------------------
\begin{subfigure}[t]{0.45\textwidth}
\centering
\begin{tikzpicture}[>=Latex, scale=0.88, transform shape]
\useasboundingbox (-1.7,-1.65) rectangle (1.8,1.5);

\node[ell] (U) at (-1.1,1.2) {$U$};

\node[
  shape=swig vsplit,
  draw,
  fill=white,
  inner sep=3pt,
  outer sep=0pt
] (A) at (-1.1,0) {
  \nodepart{left}{$A$}
  \nodepart{right}{$a$}
};

\node[ell] (Y) at (1.3,0) {$Y(a)$};

\node[ell] (AT) at (-1.1,-1.2)
{$\mathds{1}\{A\in T_g(a)\}$};

% U points to the random half A
\draw[->] (U) -- (A.120);

% U remains a parent of Y(a)
\draw[->] (U) -- (Y);

% Fixed treatment a points to Y(a)
\draw[->] (A) -- (Y);

% Natural treatment A determines the context indicator
\draw[->] (A.240) -- (AT);
\draw[->] (A.300) -- (AT);

\end{tikzpicture}
\vspace{0mm}
\caption{Template $\mathcal{G}(a)$ for $a \in \{1,2,3\}$.}
\label{fig:augmented-SWIG}
\end{subfigure}
\hfill
%
% ---------------------------------------------------------
% (b) Context-specific SWIT
% ---------------------------------------------------------
\begin{subfigure}[t]{0.45\textwidth}
\centering
\begin{tikzpicture}[>=Latex, scale=0.88, transform shape]
\useasboundingbox (-1.7,-1.65) rectangle (1.8,1.5);

\node[ell] (U) at (-1.1,1.2) {$U$};

\node[
  shape=swig vsplit,
  draw,
  fill=white,
  inner sep=3pt,
  outer sep=0pt
] (A) at (-1.1,0) {
  \nodepart{left}{$A$}
  \nodepart{right}{$a$}
};

\node[ell] (Y) at (1.3,0) {$Y(a)$};

\node[
  draw,
  rectangle,
  fill=white,
  inner sep=3pt,
  outer sep=0pt
] (AT) at (-1.1,-1.2)
{$\mathds{1}\{A\in T_g(a)\}=1$};

% U points to the random half A
\draw[->] (U) -- (A.120);

% Fixed treatment a points to Y(a)
\draw[->] (A) -- (Y);

% Natural treatment A determines the context indicator
\draw[->] (A.240) -- (AT);
\draw[->] (A.300) -- (AT);

\end{tikzpicture}
\vspace{0mm}
\caption{CS SWIT $\mathcal{G}^\star(a)$ for $a \in \{1,2,3\}$.}
\label{fig:context-SWIG-star}
\end{subfigure}

\caption{
Graphical representation of the running example.}
\label{fig:context-graphs}

\end{figure}

Consider the template $\mathcal{G}(a)$ for $a \in \{1,2,3\}$ in \autoref{fig:augmented-SWIG}, obtained from $\mathcal{G}_0(a)$ by adding the node $\mathds{1}\{A \in T_g(a)\}$ with incoming arrows from the natural treatment $A$ and the fixed intervention node $a$, and no outgoing arrows. Let
\begin{align}
    \label{augmentedorder}
    \Bigl(U, A, \mathds{1}\{A \in T_g(a) \}, Y(a) \Bigr) \qquad \text{for} \; a \in \{1,2,3\},
\end{align}
specify the order of the variables. The FFRCISTG model implies that the family of joint distributions of $(U,A,Y(a))$ for $a\in\{1,2,3\}$ obeys the SWIG ordered local Markov property relative to $\mathcal{G}_0(a)$ \parencite{richardson2023potential}. Since $\mathds{1}\{A\in T_g(a)\}$ is a deterministic function of $A$ and $a$, the family of joint distributions of \eqref{augmentedorder} also obeys this property relative to $\mathcal{G}(a)$.
 
\noindent Construct a new template $\mathcal{G}^\star(a)$ from $\mathcal{G}(a)$ by (i) relabeling the node $\mathds{1}\{A\in T_g(a)\}$ as 
$$\boxed{\mathds{1}\{A\in T_g(a)\}=1}$$ to represent the context $\{A\in T_g(a)\}$ and (ii) removing the arrow $U\rightarrow Y(a)$ to reflect the context-specific assumption in \eqref{running:additional:re}. The boxed node is referred to as a context node. By the SWIG ordered local Markov property relative to $\mathcal{G}(a)$ and assumption \eqref{running:additional:re}, the family of joint distributions of \eqref{augmentedorder} obeys the CS SWIG ordered local Markov property relative to $\mathcal{G}^\star(a)$ with context $\{A\in T_g(a)\}$ for $a\in\{1,2,3\}$. Thus, $\mathcal{G}^\star(a)$ in \autoref{fig:context-SWIG-star} is a CS SWIT.

The implied CS global Markov property states that, for disjoint sets of nodes $C$, $D$, and $E$ that are not context nodes, if $C$ and $D$ are $d$-separated given $E$ and all context nodes, then $C$ and $D$ are conditionally independent given $E$ and the event specifying the context. In $\mathcal{G}^\star(a)$, $A$ and $Y(a)$ are $d$-separated given the context node and the fixed intervention node $a$. By the CS global Markov property, this implies
\begin{align*} 
A\indep Y(a)\mid A\in T_g(a) \qquad \text{for all } a \, \in \, \{1,2,3\}, 
\end{align*}  
and hence 
\begin{align*}  
\mathds{1}\{A=a\}\indep Y(a) 
\mid A\in T_g(a) \qquad \text{for all } a \, \in \, \{1,2,3\}.
\end{align*} 
We conclude that CS exchangeability \eqref{eq:contextual-exch} holds. Together with consistency \eqref{ass:con} and positivity \eqref{ass:pos}, $E[Y(g)]$ is therefore identified by the extended g-formula \eqref{eq:contextual-gformula:e}.

The labeled DAGs in \textcite{tikka2019identifying} and \textcite{mokhtarian2022causal} cannot encode the context-specific assumption in \eqref{running:additional:re}. Their approaches encode context-specific independencies among factual variables, with \textcite{tikka2019identifying} additionally introducing intervention variables indicating static interventions, whereas \eqref{running:additional:re} involves the potential outcome $Y(a)$. This distinction matters because the context $\{A\in T_g(a)\}$ includes individuals with $A\neq a$, for whom consistency does not imply $Y(a)=Y$. Thus, \eqref{running:additional:re} cannot be replaced by an equivalent independence involving only factual variables. In Appendix E.2, we use an example from \textcite{tikka2019identifying} to demonstrate that CS SWIGs also can encode context-specific independencies among factual variables, as considered in their work. 

\section{Conclusion}
This work extends and clarifies subtleties in the identification of causal effects, with implications for graphical identification theory. The new CS exchangeability condition, together with the new CS SWIGs, allows us to reason about causal relationships and identify causal effects in settings where existing approaches are inadequate. These settings are not just theoretical curiosities. As we have shown, they arise, for example, when epidemiologists reason about causal interaction, partial exchangeability, and one-sided noncompliance. Other applications are likely to be found when the methods are more widely adopted. By introducing the notion of anti-zen regimes, we explain why, for natural treatment regimes, the SWIG representing the regime of interest is generally not the same as the graphs in which sufficient exchangeability conditions are evaluated. A direction for future work is to extend CS exchangeability and CS SWIGs to accommodate identification under longitudinal natural treatment regimes. The SWIG formalism will help facilitate this extension.

\section*{Acknowledgments}

The authors used ChatGPT (OpenAI, GPT-6) to check
grammar, identify inconsistencies in notation,
proofread mathematical arguments, and create figures.

\printbibliography

\end{document}

\renewcommand{\theequation}{S\arabic{equation}}
\renewcommand{\thefigure}{S\arabic{figure}}

\maketitle

\appendix

\noindent The appendix is organized as follows. In \autoref{app:dgp}, we present the data-generating process for the running example and verify important properties. In \autoref{app:related}, we relate CS exchangeability to existing conditions in the causal inference literature. In particular, in \autoref{example:notsufficient}, we use the running example to show that the identification result in Theorem $31$ of \textcite{richardson2013swigs} is based on an insufficient exchangeability condition. In \autoref{app:proofs}, we prove the identification result in equation (10) of the main manuscript. In \autoref{app:proofs-covariates}, we extend this result to include covariates. In \autoref{sec:contextformal}, we give a formal definition of CS SWIGs and prove the CS global Markov property, which allows us to use $d$-separation given all context nodes to verify conditional independencies within the context. In Appendix E, we present two additional applications of CS SWIGs: one-sided noncompliance in an instrumental variable setting and context-specific independencies among factual variables.

\renewcommand{\contentsname}{Contents}
\setcounter{tocdepth}{2}

\begingroup
\singlespacing
\setlength{\parskip}{0pt}
\tableofcontents
\endgroup

\setlength{\parindent}{0pt}
\setlength{\parskip}{\baselineskip}

\section{A data-generating process for the running example}
\label{app:dgp}

We provide a data-generating process (DGP1) that satisfies the assumptions in
the running example introduced in Section $2$ of the main manuscript. Let
\[
P(U=0)=0.4,
\qquad
P(U=u)=0.2
\quad\text{for }u\in\{1,2,3\}.
\]
Conditional on $U$, let $A$ have distribution
\begin{align*}
\begin{array}{c|cccc}
 & u=0 & u=1 & u=2 & u=3 \\ \hline
P(A=1\mid U=u) & 1/3 & 0 & 0 & 1 \\
P(A=2\mid U=u) & 1/3 & 1 & 0 & 0 \\
P(A=3\mid U=u) & 1/3 & 0 & 1 & 0
\end{array}.
\end{align*}

Let $Y(1)$, $Y(2)$, and $Y(3)$ be mutually independent conditional on
$U$ and jointly independent of $A$ conditional on $U$, with
\begin{align*}
\begin{array}{c|cccc}
 & u=0 & u=1 & u=2 & u=3 \\ \hline
P(Y(1)=1\mid U=u) & 0.2 & 0.7 & 0.2 & 0.2 \\
P(Y(2)=1\mid U=u) & 0.3 & 0.3 & 0.8 & 0.3 \\
P(Y(3)=1\mid U=u) & 0.4 & 0.4 & 0.4 & 0.9
\end{array}.
\end{align*}
Define the potential outcome under $g$ by, 
$$g[A] = a \; \Rightarrow \; Y(g)=Y(a) \qquad \text{for all } a \in \{1,2,3\},$$
and the observed outcome by,
$$A = a \; \Rightarrow \; Y=Y(a) \qquad \text{for all } a \in \{1,2,3\}.$$
Thus, consistency (equation (8) of the main manuscript) holds by construction. 

For $a=2$,
\[
T_g(2)=\{1,2\}.
\]
Among patients with $A\in\{1,2\}$, the treatment mechanism implies
$U\in\{0,1,3\}$. From the table above,
\[
P(Y(2)=1\mid U=u)=0.3
\qquad
\text{for all }u\in\{0,1,3\}.
\]
Hence,
\[
U\indep Y(2)\mid A\in T_g(2).
\]
By the same argument,
\[
U\indep Y(3)\mid A\in T_g(3)
\qquad\text{and}\qquad
U\indep Y(1)\mid A\in T_g(1).
\]
Thus, the context-specific assumption in equation (3) of the main manuscript is satisfied. 

Finally, positivity (equation (9) of the main manuscript) holds, as 
$$P(A = 1) = P(A = 2) = P(A = 3) = \frac{1}{3}.$$

\subsection{CS exchangeability holds}
\label{app:context-hold}

We show that DGP1 satisfies CS exchangeability (equation (6) of the main manuscript). Consider first $a=2$. For any $a'\in T_g(2)$ and $y\in\{0,1\}$,
\begin{align*}
&P(Y(2)=y\mid A=a',A\in T_g(2)) \\
=
&\sum_{u:P(U=u\mid A=a')>0}
P(Y(2)=y\mid A=a',U=u,A\in T_g(2))
P(U=u\mid A=a',A\in T_g(2))\\
=
&\sum_{u:P(U=u\mid A=a')>0}
P(Y(2)=y\mid U=u,A\in T_g(2))
P(U=u\mid A=a',A\in T_g(2))\\
=
&P(Y(2)=y\mid A\in T_g(2)).
\end{align*}
The first equality follows from the law of total probability. The second equality follows from $Y(2)\indep A\mid U$, since $(A\in T_g(2))$ is determined by $A$. The final equality follows from
$$
U\indep Y(2)\mid A\in T_g(2).
$$
Hence,
$$
A\indep Y(2)\mid A\in T_g(2).
$$
The same argument gives
$$
A\indep Y(3)\mid A\in T_g(3)
\qquad\text{and}\qquad
A\indep Y(1)\mid A\in T_g(1).
$$
Therefore,
$$
A\indep Y(a)\mid A\in T_g(a)
\qquad
\text{for every }a\in\{1,2,3\}.
$$
Since $\mathds{1}\{A=a\}$ is a function of $A$, this implies
$$
\mathds{1}\{A=a\}\indep Y(a)\mid A\in T_g(a)
\qquad
\text{for every }a\in\{1,2,3\},
$$
so CS exchangeability (equation (6) of the main manuscript) holds.

\subsection{Conventional exchangeability fails}
\label{app:conventional-fail}

It holds that 
\begin{align*}
P(Y(2)=1\mid A=1)&=0.3,
\\
P(Y(2)=1\mid A=3)
&=
0.3P(U=0\mid A=3)
+
0.8P(U=2\mid A=3) >0.3.
\end{align*}
Hence, $A  \nindep  Y(2)$. By the same argument,
$A  \nindep  Y(1)$ and $A  \nindep  Y(3)$. Thus,
\[
A\; \, \nindep \; Y(a)
\qquad
\text{for every }a\in\{1,2,3\}, 
\]
and conventional exchangeability fails for every $a\in\{1,2,3\}$. 

\subsection{Nonidentification of all static regimes}
\label{app:static-nonidentification}

We show that
$E[Y(a)]$ is not identified for any $a\in\{1,2,3\}$ by constructing an
alternative data-generating process, DGP2, that induces the same
distribution of the observed variables but different values of the static
intervention means.

Under DGP2, let
\[
A\sim\mathrm{Unif}\{1,2,3\},
\]
and let $Y(1)$, $Y(2)$, and $Y(3)$ be independent of $A$, with
\[
P(Y(1)=1)=0.2,\qquad
P(Y(2)=1)=0.3,\qquad
P(Y(3)=1)=0.4.
\]
Define the observed outcome by consistency, $Y=Y(A)$.

The observed-data distribution under DGP2 coincides with that under
DGP1. Under both data-generating processes,
\[
P(A=a)=\frac{1}{3}
\qquad
\text{for all }a\in\{1,2,3\},
\]
and
\[
P(Y=1\mid A=1)=0.2,\qquad
P(Y=1\mid A=2)=0.3,\qquad
P(Y=1\mid A=3)=0.4.
\]
Hence, DGP1 and DGP2 induce the same distribution of $(A,Y)$.

The static intervention means, however, differ. Under DGP2,
\[
E[Y(1)]=0.2,\qquad
E[Y(2)]=0.3,\qquad
E[Y(3)]=0.4,
\]
whereas under DGP1,
\[
E[Y(1)]=0.3,\qquad
E[Y(2)]=0.4,\qquad
E[Y(3)]=0.5.
\]
Thus, the two data-generating processes agree on the observed-data
distribution but disagree on $E[Y(a)]$ for every
$a\in\{1,2,3\}$. Therefore, $E[Y(a)]$ is not identified for any
$a\in\{1,2,3\}$.

\section{Relating CS exchangeability to existing conditions}
\label{app:related}

\textcite{haneuse2013estimation} consider natural treatment regimes in a one-time-point setting and use the following sufficient condition to establish identification of the distribution of $Y(g)$ under a natural treatment regime $g$ specified by $g[A],$
\begin{align}
\label{ex:AR}
A \indep Y(g[a]) \bigm| A \in \{a\} \cup \{g[a]\} \quad \forall \, a \in \mathcal{A}.  
\end{align}
This condition implies CS exchangeability (equation (6) of the main manuscript).

For a static regime $g$ that assigns $a\in\mathcal{A}$ to everyone, with $g[A] = a$, 
\begin{align*}
T_g(a)
=
\{a\}\cup\{a'\in\mathcal{A}:g[a']=a\}
=
\mathcal{A}. 
\end{align*}
Thus, CS exchangeability (equation (6) of the main manuscript) reduces to the exchangeability condition implied by the Minimal Counterfactual Model (MCM) \parencite{robins2010alternative} for static regimes,
\begin{align} 
\mathds{1}\{A=a\}\indep Y(a) \qquad 
\text{for all }a\in g(\mathcal{A}). 
\label{eq:staticreduce-exch}
\end{align}
The following example shows that \eqref{eq:staticreduce-exch} is not sufficient for identification of natural treatment regimes. This clarifies that the exchangeability condition used in Theorem 31 of \textcite{richardson2013swigs} is not sufficient for identification of natural treatment regimes. 
\begin{example}
\label{example:notsufficient}
\normalfont
Consider again the running example introduced in Section 2 of the manuscript. Let $A \sim \mathrm{Unif}\{1, 2, 3\}$, and let $g$ be the natural treatment regime specified in equation (1) of the main manuscript. We compare two models for the potential outcomes $Y(1)$, $Y(2)$, and $Y(3)$, each specifying independent Bernoulli variables given $A$ with success probabilities as follows. \\

\noindent Model 1:
\begin{align*}
\begin{array}{c|ccc} 
& a=1 & a=2 & a=3\\ 
\hline 
P(Y(1)=1\mid A=a) & 0.2 & 0.2 & 0.2\\ 
P(Y(2)=1\mid A=a) & 0.9 & 0.5 & 0.1\\ 
P(Y(3)=1\mid A=a) & 0.8 & 0.8 & 0.8 
\end{array} 
\end{align*}
Model 2:
\begin{align*}
\begin{array}{c|ccc} 
& a=1 & a=2 & a=3\\ 
\hline 
P(Y(1)=1\mid A=a) & 0.2 & 0.2 & 0.2\\ 
P(Y(2)=1\mid A=a) & 0.1 & 0.5 & 0.9\\ 
P(Y(3)=1\mid A=a) & 0.8 & 0.8 & 0.8 
\end{array} 
\end{align*}
Under both models, consistency gives
\begin{align*}
P(Y=1\mid A=1) &= P(Y(1)=1\mid A=1)=0.2,\\
P(Y=1\mid A=2) &= P(Y(2)=1\mid A=2)=0.5,\\
P(Y=1\mid A=3) &= P(Y(3)=1\mid A=3)=0.8,
\end{align*}
so the observed law of $(A,Y)$ is identical in the two models.

We now verify that \eqref{eq:staticreduce-exch} holds in both models. For $a \in \{1,3\}$, we have that $P(Y(a)=1\mid A=k)$ is constant in $k$, so $Y(a) \indep A$ and in particular $Y(a) \indep \mathds{1}\{A=a\}$ in both models. For $a=2$, we compute
\begin{align*}
P(Y(2)=1) &= \tfrac{1}{3}(0.9+0.5+0.1) = 0.5,
\end{align*}
and
\begin{align*}
P(Y(2)=1\mid \mathds{1}\{A=2\}=1) &= P(Y(2)=1\mid A=2) = 0.5,\\
P(Y(2)=1\mid \mathds{1}\{A=2\}=0) &= \tfrac{1}{2}\bigl(P(Y(2)=1\mid A=1)+P(Y(2)=1\mid A=3)\bigr)\\
&= \tfrac{1}{2}(0.9+0.1) = 0.5.
\end{align*}
because $P(Y(2)=1)=P(Y(2)=1\mid \mathds{1}\{A=2\}=k)$ for $k\in\{0,1\}$. So we have $Y(2)\indep \mathds{1}\{A=2\}$. Hence  \eqref{eq:staticreduce-exch} holds in both models.

Under regime $g$,
\begin{align*}
P(Y(g)=1)
&= \tfrac{1}{3} \bigl( P(Y(2)=1\mid A=1)
 + P(Y(3)=1\mid A=2)
 + P(Y(1)=1\mid A=3) \bigr).
\end{align*}
In Model 1, 
$$P(Y(g)=1)=\tfrac{1}{3}(0.9+0.8+0.2)\approx0.633,$$
and in Model 2, 
$$P(Y(g)=1)=\tfrac{1}{3}(0.1+0.8+0.2)\approx0.367.$$ 
The two models thus agree on the observed law of $(A,Y)$ and both satisfy \eqref{eq:staticreduce-exch}, yet yield different values of $P(Y(g)=1)$. Thus, \eqref{eq:staticreduce-exch} cannot be sufficient for identification.

By contrast, Theorem $31$ of \textcite{richardson2013swigs} implies that if consistency, positivity, and \eqref{eq:staticreduce-exch} hold, then $P(Y(g)=1)$ equals the extended g-formula
\begin{align*}
\tfrac{1}{3} P(Y=1\mid A=2)
+\tfrac{1}{3} P(Y=1\mid A=3)
+\tfrac{1}{3} P(Y=1\mid A=1)
=\tfrac{1}{3}(0.5+0.8+0.2)
=0.5,
\end{align*}
which is identical in both models but does not equal the true regime distribution in either.

\hfill $\circ$
\end{example}

\noindent The following condition is sometimes stated as sufficient for identification of natural treatment regimes,
\begin{align}
\label{ex:sarvet}
    A\indep Y(a)
\qquad
\text{for all }a\in \mathcal{A},
\end{align}
because it implies the condition in \eqref{eq:staticreduce-exch} \parencite{sarvet2026natural}. As \eqref{ex:sarvet} also implies CS exchangeability (equation (6) of the main manuscript), our identification result confirms that \eqref{ex:sarvet} is sufficient. 

Finally, we show that CS exchangeability (equation (6) of the main manuscript) is strictly weaker than \eqref{ex:AR} and \eqref{ex:sarvet}. For \eqref{ex:sarvet}, this follows from the running example, where CS exchangeability holds (\autoref{app:context-hold}) but \eqref{ex:sarvet} fails (\autoref{app:conventional-fail}). For \eqref{ex:AR}, note that under the regime in the running example, \eqref{ex:AR} and CS exchangeability coincide, because $A$ takes only two values within each set $T_g(a)$. The two conditions differ when several natural treatment values are mapped to the same value. Consider the static regime $g[A]=1$ with $\mathcal{A}=\{1,2,3\}$. Then \eqref{ex:AR} requires $A\indep Y(1)\mid A\in\{a,1\}$ for $a\in\{2,3\}$, which implies $A\indep Y(1)$, whereas CS exchangeability requires $\mathds{1}\{A=1\}\indep Y(1)$. Suppose that $P(A=a)=1/3$ for all $a\in\{1,2,3\}$, and that
\begin{align*}
P(Y(1)=1\mid A=1)=0.5,\qquad
P(Y(1)=1\mid A=2)=0.3,\qquad
P(Y(1)=1\mid A=3)=0.7.
\end{align*}
Then $P(Y(1)=1\mid A\neq 1)=0.5=P(Y(1)=1\mid A=1)$, so CS exchangeability holds, whereas \eqref{ex:AR} fails.

\section{Identification proofs}
\label{app:proofs}

\subsection{Identification proof without covariates}

In this section, we use positivity (equation (9) of the main manuscript), consistency (equation (8) of the main manuscript), and CS exchangeability (equation (6) of the main manuscript) to prove the identification result in equation (10) of the main manuscript. Let $y \in \mathcal{Y}$. It holds that
\begin{align}
\label{idproof:a}
\begin{split}
    P\left(Y(g)=y\right) = &P\left(Y(g[A])=y\right) \\
    = & \sum_{a \in g(\mathcal{A})}P\left(Y(g[A])=y \mid g[A] = a\right) P(g[A] = a) \\
    = & \sum_{a \in g(\mathcal{A})}P\left(Y(a)=y \mid g[A] = a\right) P(g[A] = a) \\
    = & \sum_{a \in g(\mathcal{A})}P\left(Y(a)=y \mid g[A] = a, A \in T_g(a)\right) P(g[A] = a).
\end{split}
\end{align}
The second equality follows by the law of total probability, the third by consistency (equation (8) of the main manuscript), and the fourth holds because $g[A] = a$ implies $A \in T_g(a)$ for all $a \in g(\mathcal{A}).$ For the next step, there are two cases to consider. Let $a \in g(\mathcal{A})$ with $P(g[A]=a)>0$.
\begin{itemize}
    \item[(I)] Assume first that $a \neq g\left[a\right]$. In this case the events $\{g[A] = a\}$ and $\{A = a\}$ are mutually exclusive. We then have,
    \begin{align*}
        P\left(Y(a)=y \mid g[A] = a, A \in T_g(a)\right) = &P\left(Y(a)=y \mid \mathds{1}\{A=a\}=0, A \in T_g(a)\right) \\
        = &P\left(Y(a)=y \mid A = a, A \in T_g(a)\right) \\
        = &P\left(Y(a)=y \mid A = a\right).
    \end{align*}
    The first equality follows because $a \neq g[a]$, so, conditional on $A \in T_g(a)$, $g[A] = a$ is equivalent to $\mathds{1}\{A=a\}=0$. The second follows by CS exchangeability (equation (6) of the main manuscript). The third follows because $A = a$ implies $A \in T_g(a).$

    \item[(II)] Assume next that $a = g\left[a\right]$. This implies $\{A = a\} \subseteq \{g[A] = a\}$, so $\{A \in T_g(a)\} = \{g[A] = a\}$. We then have,
    \begin{align*}
        P\left(Y(a)=y \mid g[A] = a, A \in T_g(a)\right) = &P\left(Y(a)=y \mid A \in T_g(a)\right) \\
        = &P\left(Y(a)=y \mid A = a, A \in T_g(a)\right) \\
        = &P\left(Y(a)=y \mid A = a\right).
    \end{align*}
    The first equality follows since $g[A] = a$ is equivalent to $A \in T_g(a)$. The second follows by CS exchangeability (equation (6) of the main manuscript). The third follows since $A = a$ implies $A \in T_g(a).$
\end{itemize}   
We conclude that  
\begin{align} 
\label{idproof:b} 
    P\left(Y(a)=y \mid g[A] = a, A \in T_g(a)\right) = P\left(Y(a)=y \mid A = a\right)
\end{align}
for all $a\in g(\mathcal{A})$ with $P(g[A]=a)>0$. It follows that 
\begin{align*}
P\left(Y(g)=y\right)  
= & \sum_{a \in g(\mathcal{A})} 
P\left(Y(a)=y \mid A = a\right) 
P(g[A] = a) \\
= & \sum_{a \in g(\mathcal{A})}
P\left(Y=y \mid A = a\right) 
P(g[A] = a),
\end{align*}
where the first equality holds by \eqref{idproof:a} and 
\eqref{idproof:b}, and the second holds by consistency 
(equation (8) of the main manuscript). For each $a^\star\in g(\mathcal{A})$,
\begin{align*}
P(g[A]=a^\star)
=
\sum_{a\in\mathcal{A}:g[a]=a^\star}P(A=a).
\end{align*}
Therefore,
\begin{align*}
P\left(Y(g)=y\right)
= & \sum_{a^\star\in g(\mathcal{A})}
P\left(Y=y\mid A=a^\star\right)
\sum_{a\in\mathcal{A}:g[a]=a^\star}P(A=a) \\
= & \sum_{a\in\mathcal{A}}
P\left(Y=y\mid A=g[a]\right)P(A=a).
\end{align*}
Observe that all conditional probabilities appearing in terms
with positive weights are well-defined under positivity
(equation (9) of the main manuscript). This establishes the identification result 
in equation (10) of the main manuscript.

\subsection{Identification proof with covariates}
\label{app:proofs-covariates}

In this section, we extend the identification result to regimes that depend on baseline covariates. Let $L$ take values in a finite set $\mathcal{L}$, and let $g:\mathcal{L}\times\mathcal{A}\to\mathcal{A}$ be a natural treatment regime that assigns treatment $g[L,A]$ as a function of $L$ and the natural treatment $A$. For each $l\in\mathcal{L}$, let
\[
g(l,\mathcal{A})
=
\{g[l,a]:a\in\mathcal{A}\}
\]
denote the set of treatment values assigned by $g$ when $L=l$. For each $l\in\mathcal{L}$ and each $a\in g(l,\mathcal{A})$, define
\begin{align}
\label{eq:Tg-covariates}
T_g(l,a)
=
\{a\}\cup
\{a'\in\mathcal{A}:g[l,a']=a\}.
\end{align}
We assume consistency,
\begin{align}
\label{ass:con-covariates}
\begin{split}
g[L,A]=a
&\;\Rightarrow\;
Y(g)=Y(a)
\qquad \text{almost surely},\\
A=a
&\;\Rightarrow\;
Y(a)=Y
\qquad \text{almost surely},
\end{split}
\end{align}
positivity,
\begin{align}
\label{ass:pos-covariates}
P(A=a, L=l)>0
\quad\Rightarrow\quad
P(A=g[l,a], L=l)>0
\end{align}
for all $l\in\mathcal{L}$ with $P(L=l)>0$ and all $a\in\mathcal{A}$, and CS exchangeability,
\begin{align}
\label{eq:contextual-exch-covariates}
\mathds{1}\{A=a\}
\indep
Y(a)
\mid
L=l,\,
A\in T_g(l,a)
\end{align}
for all $l\in\mathcal{L}$ with $P(L=l)>0$ and all $a\in g(l,\mathcal{A})$.

We use these conditions to prove
\begin{align}
\label{eq:contextual-gformula-covariates}
P\left(Y(g)=y\right) 
= 
\sum_{l\in\mathcal{L}} 
\sum_{a\in\mathcal{A}}
P\left(
Y=y\mid A=g[l,a],L=l
\right)
P(A=a\mid L=l)P(L=l) \qquad \text{for all } y \in \mathcal{Y}.
\end{align}
Let $y \in \mathcal{Y}$. It holds that
\begin{align}
\label{idproof:a-covariates}
\begin{split}
P\left(Y(g)=y\right)
={}&
\sum_{l\in\mathcal{L}}
P\left(Y(g)=y\mid L=l\right)P(L=l)
\\
={}&
\sum_{l\in\mathcal{L}}
\sum_{a^\star\in g(l,\mathcal{A})}
P\left(
Y(g)=y
\mid
g[L,A]=a^\star,L=l
\right)
P\left(g[L,A]=a^\star\mid L=l\right)P(L=l)
\\
={}&
\sum_{l\in\mathcal{L}}
\sum_{a^\star\in g(l,\mathcal{A})}
P\left(
Y(a^\star)=y
\mid
g[L,A]=a^\star,L=l
\right)
P\left(g[L,A]=a^\star\mid L=l\right)P(L=l)
\\
={}&
\sum_{l\in\mathcal{L}}
\sum_{a^\star\in g(l,\mathcal{A})}
P\left(
Y(a^\star)=y
\mid
g[L,A]=a^\star,\,
A\in T_g(l,a^\star),\,
L=l
\right)
\\
&\hspace{4cm}
P\left(g[L,A]=a^\star\mid L=l\right)P(L=l).
\end{split}
\end{align}
The first two equalities follow by the law of total probability, the third by consistency \eqref{ass:con-covariates}, and the fourth holds because, conditional on $L=l$, $g[L,A]=a^\star$ implies $A\in T_g(l,a^\star)$ for all $a^\star\in g(l,\mathcal{A})$. For the next step, fix $l\in\mathcal{L}$ with $P(L=l)>0$ and $a^\star\in g(l,\mathcal{A})$ with $P(g[L,A]=a^\star\mid L=l)>0$. There are two cases to consider.
\begin{itemize}
    \item[(I)] Assume first that $a^\star\neq g[l,a^\star]$. In this case, conditional on $L=l$, the events $\{g[L,A]=a^\star\}$ and $\{A=a^\star\}$ are mutually exclusive. We then have
    \begin{align*}
        &P\left(
        Y(a^\star)=y
        \mid
        g[L,A]=a^\star,\,
        A\in T_g(l,a^\star),\,
        L=l
        \right)
        \\
        ={}&
        P\left(
        Y(a^\star)=y
        \mid
        \mathds{1}\{A=a^\star\}=0,\,
        A\in T_g(l,a^\star),\,
        L=l
        \right)
        \\
        ={}&
        P\left(
        Y(a^\star)=y
        \mid
        A=a^\star,\,
        A\in T_g(l,a^\star),\,
        L=l
        \right)
        \\
        ={}&
        P\left(
        Y(a^\star)=y
        \mid
        A=a^\star,\,
        L=l
        \right).
    \end{align*}
    The first equality follows because $a^\star\neq g[l,a^\star]$, so, conditional on $L=l$ and $A\in T_g(l,a^\star)$, $g[L,A]=a^\star$ is equivalent to $\mathds{1}\{A=a^\star\}=0$. The second follows by CS exchangeability \eqref{eq:contextual-exch-covariates}. The third follows because $A=a^\star$ implies $A\in T_g(l,a^\star)$.

    \item[(II)] Assume next that $a^\star=g[l,a^\star]$. This implies, conditional on $L=l$, that
    $\{A=a^\star\}\subseteq\{g[L,A]=a^\star\}$, so
    \[
    \{A\in T_g(l,a^\star)\}
    =
    \{g[L,A]=a^\star\}.
    \]
    We then have
    \begin{align*}
        &P\left(
        Y(a^\star)=y
        \mid
        g[L,A]=a^\star,\,
        A\in T_g(l,a^\star),\,
        L=l
        \right)
        \\
        ={}&
        P\left(
        Y(a^\star)=y
        \mid
        A\in T_g(l,a^\star),\,
        L=l
        \right)
        \\
        ={}&
        P\left(
        Y(a^\star)=y
        \mid
        A=a^\star,\,
        A\in T_g(l,a^\star),\,
        L=l
        \right)
        \\
        ={}&
        P\left(
        Y(a^\star)=y
        \mid
        A=a^\star,\,
        L=l
        \right).
    \end{align*}
    The first equality follows because, conditional on $L=l$, $g[L,A]=a^\star$ is equivalent to $A\in T_g(l,a^\star)$. The second follows by CS exchangeability \eqref{eq:contextual-exch-covariates}. The third follows because $A=a^\star$ implies $A\in T_g(l,a^\star)$.
\end{itemize}

We conclude that
\begin{align}
\label{idproof:b-covariates}
\begin{split}
&P\left(
Y(a^\star)=y
\mid
g[L,A]=a^\star,\,
A\in T_g(l,a^\star),\,
L=l
\right)
\\
&\qquad =
P\left(
Y(a^\star)=y
\mid
A=a^\star,\,
L=l
\right)
\end{split}
\end{align}
for all $l\in\mathcal{L}$ with $P(L=l)>0$ and all $a^\star\in g(l,\mathcal{A})$ with $P(g[L,A]=a^\star\mid L=l)>0$.

It follows that
\begin{align*}
P\left(Y(g)=y\right)
={}&
\sum_{l\in\mathcal{L}}
\sum_{a^\star\in g(l,\mathcal{A})}
P\left(
Y(a^\star)=y
\mid
A=a^\star,L=l
\right)
P\left(g[L,A]=a^\star\mid L=l\right)P(L=l)
\\
={}&
\sum_{l\in\mathcal{L}}
\sum_{a^\star\in g(l,\mathcal{A})}
P\left(
Y=y
\mid
A=a^\star,L=l
\right)
P\left(g[L,A]=a^\star\mid L=l\right)P(L=l),
\end{align*}
where the first equality holds by \eqref{idproof:a-covariates} and \eqref{idproof:b-covariates}, and the second holds by consistency \eqref{ass:con-covariates}.

For each $l\in\mathcal{L}$ with $P(L=l)>0$ and $a^\star\in g(l,\mathcal{A})$,
\begin{align*}
P\left(g[L,A]=a^\star\mid L=l\right)
=
\sum_{a\in\mathcal{A}:g[l,a]=a^\star}
P(A=a\mid L=l).
\end{align*}
Therefore,
\begin{align*}
P\left(Y(g)=y\right)
={}&
\sum_{l\in\mathcal{L}}
\sum_{a^\star\in g(l,\mathcal{A})}
P\left(
Y=y\mid A=a^\star,L=l
\right)
\sum_{a\in\mathcal{A}:g[l,a]=a^\star}
P(A=a\mid L=l)P(L=l)
\\
={}&
\sum_{l\in\mathcal{L}}
\sum_{a\in\mathcal{A}}
P\left(
Y=y\mid A=g[l,a],L=l
\right)
P(A=a\mid L=l)P(L=l).
\end{align*}
Observe that all conditional probabilities appearing in terms
with positive weights are well-defined under positivity \eqref{ass:pos-covariates}. This establishes the extended $g$-formula in \eqref{eq:contextual-gformula-covariates}.

\section{A definition of CS SWIGs}
\label{sec:contextformal}

Let $V = \{1, \ldots, p\}$ index the factual variables $\{X_i \, : \, i \in V\}$ and let $A \subseteq V$ index the subset of intervention variables. Assume that all variables are discrete. Let $\mathcal{X}_i$ denote the state space for the variable $X_i$. For $B \subseteq V$, let $X_B = \{X_i \, : \, i \in B\},$ and let $\mathcal{X}_B = \times_{i \in B} \mathcal{X}_i$ denote its state space. 

Let $X_i(a)$ denote the potential variable corresponding to $X_i$ under the intervention setting $A$ to $a$, and let $X_B(a)=\{X_i(a):i\in B\}$ for all $a\in\mathcal X_A$. For $B\subseteq C\subseteq V$ and $x_C\in\mathcal X_C$, on the event $\{X_C=x_C\}$, let $x_B$ denote the corresponding value of $X_B$. With a slight abuse of notation, as elsewhere in this manuscript, we will often use $B$ to refer to the set of random variables $X_B$. 

Let $\mathcal{G}$ be a DAG with vertex set $V$. Assume that $X_V$ follows an FFRCISTG model with respect to $\mathcal{G}.$ Let $\operatorname{pa}_{\mathcal{G}}(i)$ denote the parents of $i$ in $\mathcal{G}$. Let $1 \prec \ldots \prec p$ be the total ordering of $V$, and assume that it is topological for $\mathcal G$, and let
$\operatorname{pre}_{\prec}(i)=\{1,\ldots,i-1\}$ denote the indices that precede $i$ under this ordering. 

For $a\in\mathcal X_A$, let $\mathcal G(a)$ denote the single-world intervention graph (SWIG) obtained from $\mathcal G$ under an intervention that sets the variables indexed by $A$ to $a$, using uniform labeling \parencite{richardson2023potential}. We refer to $\mathcal G(a)$ over $a\in\mathcal X_A$ as the corresponding single-world intervention template (SWIT), representing one SWIG for each $a\in\mathcal X_A$. 

\subsection{The SWIG ordered local Markov property} 

Under the FFRCISTG model, the family of joint distributions of $X_V(a)$, for $a\in\mathcal X_A$, obeys the SWIG ordered local Markov property for $\mathcal G$ under $\prec$ \parencite{richardson2023potential}. That is, for all $i\in V$, $a\in\mathcal X_A$, and $x_{\operatorname{pre}_{\prec}(i)}\in\mathcal X_{\operatorname{pre}_{\prec}(i)}$,
\begin{align}
P\left(
X_i(a)=x_i
\mid
X_{\operatorname{pre}_{\prec}(i)}(a) = 
x_{\operatorname{pre}_{\prec}(i)}
\right),
\end{align}
for a given $x_i\in\mathcal X_i$, is a function only of $a_{\operatorname{pa}_{\mathcal G}(i)\cap A}$ and $x_{\operatorname{pa}_{\mathcal G}(i)\setminus A}.$ In words, under an intervention setting $A$ to $a$, the distribution of $X_i(a)$ given its predecessors depends only on the values assigned to intervention variables that are parents of $X_i$ in $\mathcal{G}$ and the values of its other, random parents in $\mathcal{G}$.

\subsection{Defining the context}

The context is defined by a set specifying a restricted set of intervention values, a subpopulation, or both.

Let $B \subseteq A$ index a subset of the intervention variables, and let $b^\star \in \mathcal X_{B}$ denote a predefined value. Define $\mathcal C(b^\star) = \left\{ a\in\mathcal X_A : a_{B}=b^\star \right\}.$ Thus, $\mathcal C(b^\star)$ contains the intervention values under which the variables indexed by $B$ are fixed to $b^\star$, while the remaining intervention variables take any value. If $B = \emptyset$, there is no restriction on the intervention values, and $\mathcal C(b^\star) = \mathcal{X}_A$.

Let $Q \subseteq V$ index a subset of the factual variables, and let $q^\star \in\mathcal X_Q$ denote a predefined value such that $P\bigl(X_Q(a)=q^\star\bigr)>0$ for all $a\in\mathcal C(b^\star)$. For each $a\in\mathcal C(b^\star)$, the event
$\{X_Q(a)=q^\star\}$ specifies a subpopulation
under the intervention setting $A$ to $a$. If $Q = \emptyset$, the context is not restricted to a particular subpopulation. 

The context is defined by the set $\mathcal C(b^\star)$ and the event $\{X_Q(a)=q^\star\}$ for all $a \in \mathcal C(b^\star)$. We refer to the nodes $Q$ as the context nodes and the corresponding variables $X_Q$ as the context variables. 

For example, in our running example in
Subsection 5.3, there is no
restriction on the intervention values, so
$B=\emptyset$. The context is specified
entirely by the event
\[
\left\{
\mathds{1}\{A\in T_g(a)\}=1
\right\}
=
\left\{A\in T_g(a)\right\} \qquad \text{for }
\; a\in\{1,2,3\}.
\]
In contrast, in the interaction example in
Subsection 5.2, there is no
subpopulation restriction, so $Q=\emptyset$.
The context is specified entirely by restricting
the intervention values to
\[
\mathcal C(0)=\{(0,0),(1,0)\}.
\]

\subsection{Defining CS SWIGs} 

We construct a CS SWIT by removing arrows from a conventional SWIT to encode additional restrictions that hold within a specified context.

Let $\mathcal G^\star(a)$ be a template for $a\in\mathcal C(b^\star)$ obtained from the SWIT $\mathcal G(a)$ for $a\in\mathcal C(b^\star)$ by removing a subset of the arrows. More generally, the SWIT $\mathcal G(a)$, for $a\in\mathcal C(b^\star)$, may be augmented with nodes that are deterministic functions of their random and fixed parents, as in subsection~5.3 of the main manuscript, provided that the family of distributions of the variables in the augmented template obeys the SWIG ordered local Markov property relative to it \parencite{richardson2023potential}. 

For each $i \in V$ and $a \in \mathcal{C}(b^\star),$ let 
\[
\operatorname{fpa}_{\mathcal G^\star(a)}(i)
=
\left\{
j\in A :
a_j \to X_i(a)
\text{ in }
\mathcal G^\star(a)
\right\},
\]
denote the indices of the fixed parents of $i$ in $\mathcal{G}^\star(a)$, and let 
\[
\operatorname{rpa}_{\mathcal G^\star(a)}(i)
=
\left\{
j\in V :
X_j(a) \to X_i(a)
\text{ in }
\mathcal G^\star(a)
\right\},
\]
denote the indices of the random parents of $i$ in $\mathcal{G}^\star(a)$.

Assume that, for every $i\in V$ and
$x_i\in\mathcal X_i$, the conditional probability
\begin{align}
P\left(
X_i(a)=x_i
\mid
X_{\operatorname{pre}_{\prec}(i)\setminus Q}(a)
=
x_{\operatorname{pre}_{\prec}(i)\setminus Q},\,
X_{\operatorname{pre}_{\prec}(i)\cap Q}(a)
=
q^\star_{\operatorname{pre}_{\prec}(i)\cap Q}
\right)
\end{align}
is a function only of $a_{\operatorname{fpa}_{\mathcal G^\star(a)}(i) \setminus B}$ and $x_{\operatorname{rpa}_{\mathcal G^\star(a)}(i) \setminus Q}$, for all $a\in\mathcal C(b^\star)$ and $x_{\operatorname{pre}_{\prec}(i)\setminus Q} \in\mathcal X_{\operatorname{pre}_{\prec}(i)\setminus Q}$ for which the conditioning event has positive probability.

If this holds, we say that the family of joint  distributions of $X_V(a)$ for $a\in\mathcal C(b^\star)$ obeys the \emph{CS SWIG ordered local Markov property} 
relative to $(\mathcal G^\star(a),\prec)$ with context $\{X_Q(a)=q^\star\}$ for $a\in\mathcal C(b^\star)$, and that $\mathcal G^\star(a)$ is a CS SWIT relative 
to $\prec$ with this context.

In words, this defining property states that the conditional distribution of each variable $X_i(a)$, given its
non-context predecessors and the context variables
among its predecessors fixed at $q^\star$, depends only on the values of its fixed parents not indexed by $B$ and the values of its random parents not indexed by $Q$ in $\mathcal G^\star(a)$. Thus, arrows may be removed based on restrictions
that hold within the specified context, even when these restrictions do not hold outside it.

The arrows that can be removed may depend on the ordering. 
In our running example, $\mathds{1}\{A \in T_g(a)\}$ precedes $Y(a)$ in the ordering in equation (14) of the main manuscript for every $a \in \{1,2,3\}$. We can therefore use the context-specific assumption in equation (5) of the main manuscript when considering the conditional distribution of $Y(a)$. This assumption implies that the conditional distribution of
$Y(a)$ given $U$, $A$, and $\{\mathds{1}\{A \in T_g(a)\}=1\}$
does not depend on $U$. The arrow from $U$ to $Y(a)$ can therefore be removed in the CS SWIT $\mathcal{G}^\star(a)$ in Figure 5B of the main manuscript for $a \in \{1,2,3\}$. We would not be able to remove this arrow under a topological ordering where $Y(a)$ precedes $\mathds{1}\{A \in T_g(a)\}$.

\subsection{The CS global Markov property} 
\label{app:csgmp}

We show that CS SWIGs satisfy a restricted version of the global Markov property, referred to as the \emph{CS global Markov property}. Under this property, we can use $d$-separation in CS SWIGs given the context nodes, to establish conditional independencies conditional on the event $\{X_Q(a) = q^\star\}$. 

In general, the joint distribution of $X_V(a)$ under an FFRCISTG model with respect to $\mathcal{G}$ need not factorize according to $\mathcal{G}^\star(a)$, because arrows are removed based on assumptions that hold only within the specified context. The following lemma addresses this by constructing, for each $a \in \mathcal{C}(b^\star)$, an auxiliary probability measure $P^\dagger$ that factorizes according to $\mathcal{G}^\star(a)$ for $a \in \mathcal{C}(b^\star)$ and agrees with $P$ on the event $\{X_Q(a) = q^\star\}$. 

\begin{lemma}
\label{lem:context-specific-distribution}
Let $\mathcal G^\star(a)$ be a CS SWIT with context
$\{X_Q(a)=q^\star\}$ for $a\in\mathcal C(b^\star)$. For every
$a\in\mathcal C(b^\star)$, there exists a probability measure
$P^\dagger$ on $X_V(a)$ that factorizes according to
$\mathcal G^\star(a)$ and satisfies
\begin{align}
\label{eq:context-specific-distributions-equal}
P^\dagger\left(
X_{V\setminus Q}(a)=x_{V\setminus Q},
X_Q(a)=q^\star
\right)
=
P\left(
X_{V\setminus Q}(a)=x_{V\setminus Q},
X_Q(a)=q^\star
\right),
\end{align}
for all $x_{V\setminus Q}\in\mathcal X_{V\setminus Q}$.
\end{lemma}

\begin{proof}
Let $a\in\mathcal C(b^\star)$. Define a function $P^\dagger$ on $X_V(a)$ by
\begin{align}
\label{graph:cont:pdagger}
\begin{split}
&P^\dagger\left(
X_V(a)=x_V
\right)
\\
={}&
\prod_{i\in V}
P\left(
X_i(a)=x_i
\mid
X_{\operatorname{rpa}_{\mathcal G^\star(a)}(i)}(a)
=
x_{\operatorname{rpa}_{\mathcal G^\star(a)}(i)},
\,
X_{(\operatorname{pre}_{\prec}(i)\cap Q)
\setminus
\operatorname{rpa}_{\mathcal G^\star(a)}(i)}(a)
=
q^\star_{(\operatorname{pre}_{\prec}(i)\cap Q)
\setminus
\operatorname{rpa}_{\mathcal G^\star(a)}(i)}
\right)
\\
\end{split}
\end{align}
for all $x_V\in\mathcal X_V$. For conditioning events
with probability zero, we define the corresponding
conditional probability mass functions arbitrarily.

The right-hand side of \eqref{graph:cont:pdagger}
is non-negative for all $x_V\in\mathcal X_V$ and
\begin{align*}
\sum_{x_V\in\mathcal X_V}
P^\dagger\left(
X_V(a)=x_V
\right)
=1,
\end{align*}
where the equality follows by summing the variables out in reverse
order under $\prec$. At each step, the corresponding conditional
probability mass function sums to one. We conclude that $P^\dagger$
is a probability measure.

For each $i \in V$ and a given $x_i \in \mathcal{X}_i$, the corresponding factor in \eqref{graph:cont:pdagger}, as a function of $x_V$, depends only on the values of the random parents of $X_i(a)$ in $\mathcal{G}^\star(a)$. It follows that $P^\dagger$ factorizes with respect to
$\mathcal G^\star(a)$.

Let $x_{V\setminus Q} \in \mathcal{X}_{V\setminus Q}$ and consider 
\begin{align*}
P^\dagger\left(
X_{V\setminus Q}(a)=x_{V\setminus Q},
X_Q(a)=q^\star
\right),
\end{align*}
where the context variables are set to their predefined context values $q^\star$. From the definition of $P^\dagger$ in 
\eqref{graph:cont:pdagger}, this is equal to 
\begin{align*}
&\prod_{i\in V}
P\left(
X_i(a)=x_i
\mid
X_{\operatorname{rpa}_{\mathcal G^\star(a)}(i)
\setminus Q}(a)
=
x_{\operatorname{rpa}_{\mathcal G^\star(a)}(i)
\setminus Q},
\,
X_{\operatorname{pre}_{\prec}(i)\cap Q}(a)
=
q^\star_{\operatorname{pre}_{\prec}(i)\cap Q}
\right). 
\end{align*}
First, suppose that $P(X_V(a)=x_V)>0$.
Then every conditioning event in the chain rule
has positive probability. By the CS SWIT ordered
local Markov property, the random non-context
parents in each factor can be replaced by all
non-context predecessors. Hence, the above is equal to
\begin{align*}
&
\prod_{i\in V}
P\left(
X_i(a)=x_i
\mid
X_{\operatorname{pre}_{\prec}(i)\setminus Q}(a)
=
x_{\operatorname{pre}_{\prec}(i)\setminus Q},
\,
X_{\operatorname{pre}_{\prec}(i)\cap Q}(a)
=
q^\star_{\operatorname{pre}_{\prec}(i)\cap Q}
\right). 
\end{align*}
By the chain rule, this product equals
\begin{align*}
P\left(
X_V(a)=x_V
\right)
=
P\left(
X_{V\setminus Q}(a)=x_{V\setminus Q},
X_Q(a)=q^\star
\right).
\end{align*}

Next, suppose that $P(X_V(a)=x_V)=0$.
Let $i^\star$ be the first index under $\prec$
such that
\[
P\left(
X_{\operatorname{pre}_{\prec}(i^\star)
\cup\{i^\star\}}(a)
=
x_{\operatorname{pre}_{\prec}(i^\star)
\cup\{i^\star\}}
\right)=0.
\]
Then
\[
P\left(
X_{\operatorname{pre}_{\prec}(i^\star)}(a)
=
x_{\operatorname{pre}_{\prec}(i^\star)}
\right)>0.
\]
By the CS SWIT ordered local Markov property,
the factor indexed by $i^\star$ in
\eqref{graph:cont:pdagger} equals zero.
Hence,
\[
P^\dagger(X_V(a)=x_V)
=
P(X_V(a)=x_V)=0.
\]

Thus, \eqref{eq:context-specific-distributions-equal}
holds for all
$x_{V\setminus Q}\in\mathcal X_{V\setminus Q}$.
\end{proof}

The next result shows that $d$-separation in a CS SWIG,
given all context nodes, implies the corresponding
conditional independence within the specified context.

\begin{theorem}[CS global Markov property]
\label{thm:context-specific-global-markov}
Let $\mathcal G^\star(a)$ be a CS SWIT with context $\{X_Q(a)=q^\star\}$ for $a\in\mathcal C(b^\star)$. For any $a\in\mathcal C(b^\star)$ and pairwise disjoint sets of indices $C,D,E\subseteq V\setminus Q$, if
\begin{align}
C(a)\perp_d D(a)\mid E(a),Q(a)
\qquad [\mathcal G^\star(a)],
\end{align}
then
\begin{align}
X_C(a)\indep X_D(a)
\mid X_E(a),X_Q(a)=q^\star.
\label{eq:context-specific-indep}
\end{align}
\end{theorem}

\begin{proof}
Let $a\in\mathcal C(b^\star)$. By \autoref{lem:context-specific-distribution}, there exists a probability measure $P^\dagger$ that factorizes according to $\mathcal G^\star(a)$ and satisfies \eqref{eq:context-specific-distributions-equal} on the event $\{X_Q(a)=q^\star\}$. Hence, by the global Markov property,
\begin{align*}
C(a)\perp_d D(a)\mid E(a),Q(a)
\qquad [\mathcal G^\star(a)]
\end{align*}
implies
\begin{align*}
X_C(a)\indep_{P^\dagger} X_D(a)
\mid X_E(a),X_Q(a).
\end{align*}
In particular,
\begin{align*}
X_C(a)\indep_{P^\dagger} X_D(a)
\mid X_E(a),X_Q(a)=q^\star.
\end{align*}
Since $P^\dagger$ and $P$ satisfy \eqref{eq:context-specific-distributions-equal} on the event $\{X_Q(a)=q^\star\}$, it follows that
\begin{align*}
X_C(a)\indep X_D(a)
\mid X_E(a),X_Q(a)=q^\star.
\end{align*}
\end{proof}

\subsection{Remarks}

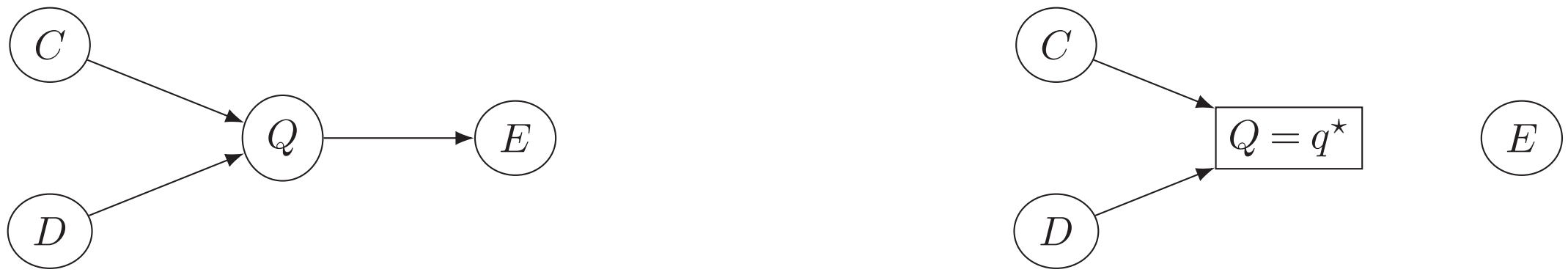
\begin{figure}[h]
\centering

\tikzset{
  line width=0.8pt,
  every node/.style={font=\small},
  ell/.style={draw, ellipse, fill=white, inner sep=3pt},
  rect/.style={draw, rectangle, fill=white, inner sep=3pt}
}

% ---------------------------------------------------------
% (a) Conventional DAG
% ---------------------------------------------------------
\begin{subfigure}[t]{0.45\textwidth}
\centering
\begin{tikzpicture}[>=Latex, scale=1.05, transform shape]
\useasboundingbox (-2.5,-1.5) rectangle (2.5,1.5);

\node[ell] (C) at (-2,0.8) {$C$};
\node[ell] (D) at (-2,-0.8) {$D$};
\node[ell] (Q) at (0,0) {$Q$};
\node[ell] (E) at (2,0) {$E$};

\draw[->] (C) -- (Q);
\draw[->] (D) -- (Q);
\draw[->] (Q) -- (E);

\end{tikzpicture}
\caption{DAG $\mathcal G$.}
\label{fig:dsep-dag}
\end{subfigure}
\hfill
% ---------------------------------------------------------
% (b) Context-specific DAG
% ---------------------------------------------------------
\begin{subfigure}[t]{0.45\textwidth}
\centering
\begin{tikzpicture}[>=Latex, scale=1.05, transform shape]
\useasboundingbox (-2.5,-1.5) rectangle (2.5,1.5);

\node[ell] (C) at (-2,0.8) {$C$};
\node[ell] (D) at (-2,-0.8) {$D$};
\node[rect] (Q) at (0,0) {$Q=q^\star$};
\node[ell] (E) at (2,0) {$E$};

\draw[->] (C) -- (Q);
\draw[->] (D) -- (Q);

\end{tikzpicture}
\caption{CS DAG $\mathcal G^\star$.}
\label{fig:dsep-csdag}
\end{subfigure}

\caption{A DAG and a CS DAG with context $\{Q=q^\star\}$.}
\label{fig:dsep-change}
\end{figure}

\begin{remark}[Relevant $d$-separations can both appear and disappear] When constructing a CS SWIT, removing arrows can introduce new $d$-separations. For example, in Subsection 5.1, $A$ and $Y(0)$ are not $d$-separated in the SWIG $\mathcal{G}(0)$ represented by the SWIT in Figure 3B, but are $d$-separated in the CS SWIG $\mathcal{G}^\star(0)$ in Figure 3C. By the CS global Markov property, this implies that $A$ and $Y(0)$ are independent. This independence cannot be verified by $d$-separation in $\mathcal{G}(0)$. 

Relevant $d$-separations can also disappear because the CS global Markov property requires $d$-separation given all context nodes. For example, let $\mathcal{G}^\star$ in \autoref{fig:dsep-csdag} be a CS DAG with context $\{Q = q^\star\}$ constructed from the DAG $\mathcal{G}$ in \autoref{fig:dsep-dag}. The nodes $C$ and $D$ are $d$-separated in $\mathcal{G}$, which, by the global Markov property, implies that $C$ and $D$ are independent. However, they are not $d$-separated given the context node $\boxed{Q = q^\star}$ in $\mathcal{G}^\star$, so this independence cannot be verified by the CS global Markov property in $\mathcal{G}^\star$.
\end{remark}

\begin{remark}[When there is no event specifying the context] If $Q = \emptyset$, the context is defined entirely by the set $\mathcal{C}(b^\star)$, and the CS global Markov property reduces to the conventional global Markov property for all $a \in \mathcal{C}(b^\star).$ This is the case in the examples on partial exchangeability in Subsection 5.1 and interaction in Subsection 5.2 of the main manuscript, and one-sided noncompliance in \autoref{sec:instrument}. Following the reasoning in the previous remark, relevant d-separations can appear but cannot disappear when $Q = \emptyset$. 
\end{remark} 

\begin{remark}[When there is no restriction on the intervention values]
If $B=\emptyset$, there is no restriction on the intervention values, so $\mathcal{C}(b^\star)=\mathcal{X}_A$, and the context is specified entirely by the event $\{X_Q(a)=q^\star\}$ for all $a\in\mathcal{X}_A$. This is the case in the running example in subsection 5.3 of the main manuscript.
\end{remark}

\begin{remark}[When there is no intervention]
If $A=\emptyset$, there are no intervention variables, and the conventional SWIT reduces to the DAG $\mathcal{G}$. A CS SWIT can then be constructed by removing arrows directly from $\mathcal{G}$. We refer to the resulting graph as a CS DAG. This is the case in the example in \autoref{app:csdag}.
\end{remark}

\begin{remark}[Graphical convention for context nodes]
When drawing CS SWITs, we label each context node
$i \in Q$, for $a\in\mathcal C(b^\star)$, as
\[
\boxed{X_i(a)=q_i^\star}.
\]
This graphical convention emphasizes that, for each
$a\in\mathcal C(b^\star)$, the CS SWIT encodes
conditional independencies within the context
$\{X_Q(a)=q^\star\}$, as illustrated in
Figure 5B of the main manuscript.
\end{remark}

\section{Additional applications of CS SWIGs}

\subsection{Instrumental variable with one-sided noncompliance}
\label{sec:instrument}
 
In many randomized experiments, individuals assigned to the control arm cannot access treatment. This context-specific restriction, known as one-sided noncompliance or one-sided treatment access, can be encoded in CS SWITs. \textcite{sommer1991estimating} consider a randomized trial of vitamin A supplementation among children in Aceh, northern Sumatra, Indonesia, in which villages were randomized to a supplementation program or to a control group. Supplements were distributed through the program. None of the children assigned to the control group received supplements, whereas about $20\%$ of the children assigned to the program did not. This trial is a standard example of one-sided noncompliance \parencite{sommer1991estimating, balke1997bounds, imbens2015causal}. 

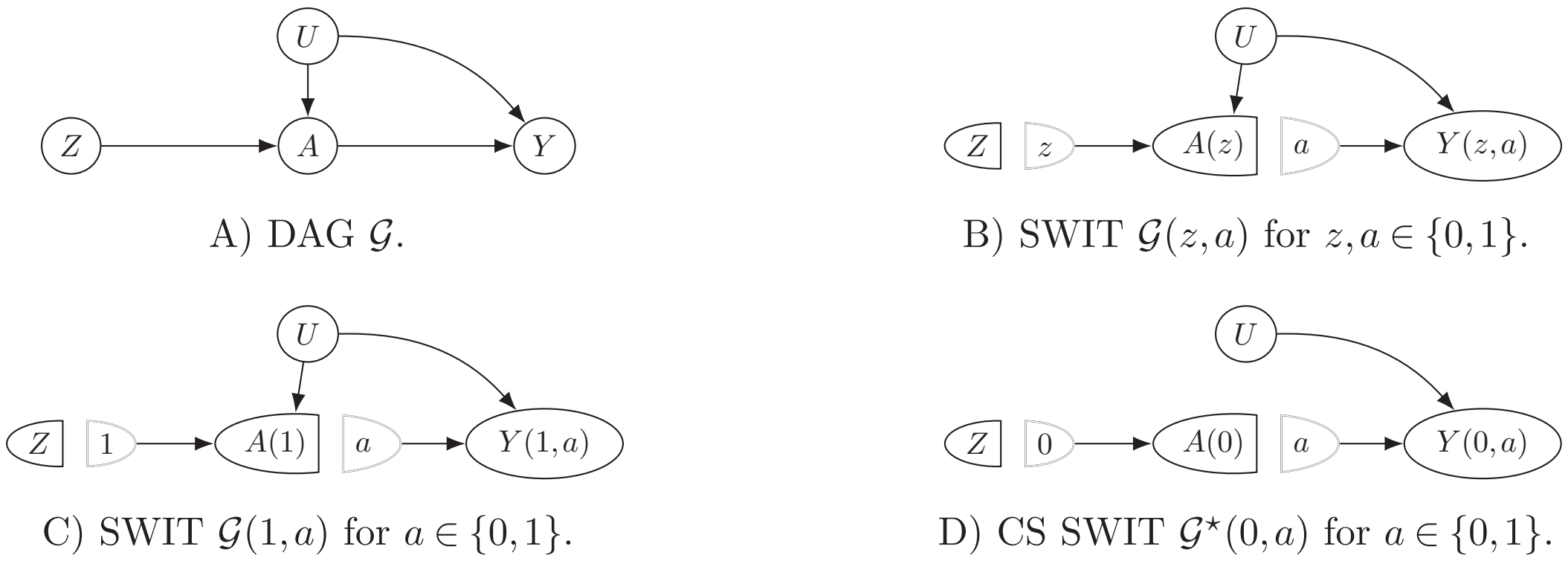
\begin{figure}[h]
\centering
\tikzset{
  line width=0.8pt,
  every node/.style={font=\small},
  ell/.style={draw, ellipse, fill=white, inner sep=3pt},
  rect/.style={draw, rectangle, fill=white, inner sep=3pt},
  swig vsplit={gap=8pt, inner line width right=0.3pt}
}

%%%%%%%%%%%%%%%%%%%%%%%%%%%%%%%%%%%%%%%%%%%%%%%%%%%%%%%%%%%%
%% Row 1
%%%%%%%%%%%%%%%%%%%%%%%%%%%%%%%%%%%%%%%%%%%%%%%%%%%%%%%%%%%%

%%%%%%%%%%%%%%%%%%%%%%%%%%%%%%%%%%%%%%%%%%%%%%%%%%%%%%%%%%%%
%% (a) DAG G
%%%%%%%%%%%%%%%%%%%%%%%%%%%%%%%%%%%%%%%%%%%%%%%%%%%%%%%%%%%%
\begin{subfigure}[t]{0.45\textwidth}
\centering
\begin{tikzpicture}[>=Latex, scale=0.78, transform shape]
\useasboundingbox (-3.0,-1.4) rectangle (3.0,1.5);

\node[ell] (Z) at (-2.7,0) {$Z$};
\node[ell] (A) at (0,0) {$A$};
\node[ell] (Y) at (2.7,0) {$Y$};
\node[ell] (U) at (0,1.25) {$U$};

\draw[->] (Z) -- (A);
\draw[->] (A) -- (Y);
\draw[->] (U) -- (A);
\draw[->] (U) to[bend left=25] (Y);

\end{tikzpicture}

\vspace{-7mm}
\caption{DAG $\mathcal{G}$.}
\label{fig:iv-DAG}
\end{subfigure}
\hspace{0.04\textwidth}
%
%%%%%%%%%%%%%%%%%%%%%%%%%%%%%%%%%%%%%%%%%%%%%%%%%%%%%%%%%%%%
%% (b) SWIT G(z,a)
%%%%%%%%%%%%%%%%%%%%%%%%%%%%%%%%%%%%%%%%%%%%%%%%%%%%%%%%%%%%
%
\begin{subfigure}[t]{0.45\textwidth}
\centering
\begin{tikzpicture}[>=Latex, scale=0.78, transform shape]
\useasboundingbox (-3.0,-1.4) rectangle (3.0,1.5);

\node[shape=swig vsplit] (Z) at (-2.7,0)
{\nodepart{left}{$Z$}\nodepart{right}{$z$}};

\node[shape=swig vsplit] (A) at (0,0)
{\nodepart{left}{$A(z)$}\nodepart{right}{$a$}};

\node[ell] (Y) at (2.7,0) {$Y(z,a)$};
\node[ell] (U) at (0,1.25) {$U$};

\draw[->] (Z) -- (A);
\draw[->] (A) -- (Y);
\draw[->] (U) -- (A.90);
\draw[->] (U) to[bend left=25] (Y);

\end{tikzpicture}

\vspace{-7mm}
\caption{SWIT $\mathcal{G}(z,a)$ for $z,a\in\{0,1\}$.}
\label{fig:iv-SWIG}
\end{subfigure}

\vspace{0.35cm}

%%%%%%%%%%%%%%%%%%%%%%%%%%%%%%%%%%%%%%%%%%%%%%%%%%%%%%%%%%%%
%% Row 2
%%%%%%%%%%%%%%%%%%%%%%%%%%%%%%%%%%%%%%%%%%%%%%%%%%%%%%%%%%%%

%%%%%%%%%%%%%%%%%%%%%%%%%%%%%%%%%%%%%%%%%%%%%%%%%%%%%%%%%%%%
%% (c) SWIT for Z = 1
%%%%%%%%%%%%%%%%%%%%%%%%%%%%%%%%%%%%%%%%%%%%%%%%%%%%%%%%%%%%
\begin{subfigure}[t]{0.45\textwidth}
\centering
\begin{tikzpicture}[>=Latex, scale=0.78, transform shape]
\useasboundingbox (-3.0,-1.4) rectangle (3.0,1.5);

\node[shape=swig vsplit] (Z) at (-2.7,0)
{\nodepart{left}{$Z$}\nodepart{right}{$1$}};

\node[shape=swig vsplit] (A) at (0,0)
{\nodepart{left}{$A(1)$}\nodepart{right}{$a$}};

\node[ell] (Y) at (2.7,0) {$Y(1,a)$};
\node[ell] (U) at (0,1.25) {$U$};

\draw[->] (Z) -- (A);
\draw[->] (A) -- (Y);
\draw[->] (U) -- (A.90);
\draw[->] (U) to[bend left=25] (Y);

\end{tikzpicture}

\vspace{-7mm}
\caption{SWIT $\mathcal{G}(1,a)$ for $a\in\{0,1\}$.}
\label{fig:iv-SWIG1}
\end{subfigure}
\hspace{0.04\textwidth}
%
%%%%%%%%%%%%%%%%%%%%%%%%%%%%%%%%%%%%%%%%%%%%%%%%%%%%%%%%%%%%
%% (d) Context-specific SWIT for Z = 0
%%%%%%%%%%%%%%%%%%%%%%%%%%%%%%%%%%%%%%%%%%%%%%%%%%%%%%%%%%%%
%
\begin{subfigure}[t]{0.45\textwidth}
\centering
\begin{tikzpicture}[>=Latex, scale=0.78, transform shape]
\useasboundingbox (-3.0,-1.4) rectangle (3.0,1.5);

\node[shape=swig vsplit] (Z) at (-2.7,0)
{\nodepart{left}{$Z$}\nodepart{right}{$0$}};

\node[shape=swig vsplit] (A) at (0,0)
{\nodepart{left}{$A(0)$}\nodepart{right}{$a$}};

\node[ell] (Y) at (2.7,0) {$Y(0,a)$};
\node[ell] (U) at (0,1.25) {$U$};

\draw[->] (Z) -- (A);
\draw[->] (A) -- (Y);

% No arrow U -> A(0) under one-sided treatment access
\draw[->] (U) to[bend left=25] (Y);

\end{tikzpicture}

\vspace{-7mm}
\caption{CS SWIT $\mathcal{G}^\star(0,a)$ for $a\in\{0,1\}$.}
\label{fig:iv-SWIG0}
\end{subfigure}

\caption{
Graphical representation of one-sided noncompliance in an instrumental variable setting \parencite{robins1994}.
}
\label{fig:iv-one-sided}

\end{figure}

Let $Z\in\{0,1\}$ denote randomized assignment, where $Z=1$ denotes assignment to the supplementation program and $Z=0$ denotes assignment to the control group. Let $A\in\{0,1\}$ indicate vitamin A supplementation, $Y$ denote mortality after 12 months, and $U$ denote unmeasured characteristics affecting both treatment received and mortality. Suppose that $\mathcal{G}$ in \autoref{fig:iv-DAG} specifies the causal model. The SWIT $\mathcal{G}(z,a)$ resulting from intervening to set $Z$ to $z$ and $A(z)$ to $a$ in $\mathcal{G}$ for $z, a \in \{0,1\}$ is shown in \autoref{fig:iv-SWIG}. Vitamin A supplementation is not available to children assigned to the control group. It follows that
\begin{align}
\label{iv:csassumption}
    A(0) = 0 \qquad \text{almost surely.}
\end{align}
This assumption is context-specific because it restricts treatment only under assignment to the control group. In particular, \eqref{iv:csassumption} implies that the distribution of $A(0)$ does not vary with $U$. We encode this consequence of \eqref{iv:csassumption} by removing the arrow $U \rightarrow A(0)$ from the template $\mathcal{G}(0,a)$ for $a \in \{0,1\}$. Under the FFRCISTG model with respect to $\mathcal{G}$ and \eqref{iv:csassumption}, it holds that the resulting template $\mathcal{G}^\star(0,a)$ for $a \in \{0,1\}$, shown in \autoref{fig:iv-SWIG0}, is a CS SWIT with context defined by the restricted set of intervention values $\{(0,0), (0,1)\}$. The CS SWIT $\mathcal{G}^\star(0,a)$ gives a more accurate representation of the causal structure than the conventional SWIT $\mathcal{G}(0,a)$, which allows the distribution of $A(0)$ to depend on $U$.

The causal graphs in \autoref{fig:iv-one-sided} do not imply identification of the average treatment effect (ATE), $E[Y(1)] - E[Y(0)]$, where $Y(a)$ is the potential outcome under treatment $a \in \{0,1\}$, because the unmeasured $U$ is a common cause of $A(1)$ and $Y(1, a)$ for both $a \in \{0,1\}.$ The context-specific restriction \eqref{iv:csassumption} can, however, be used to identify the ATT. Assume that $0 < P(Z = 1) < 1$ and $P(A = 1 \mid Z = 1) > 0$. Then
\begin{align}
\label{iv:att}
    E[Y(1) \mid A = 1] - E[ Y(0) \mid A = 1] = \frac{E[Y\mid Z = 1] - E[Y \mid Z = 0]}{P(A = 1 \mid Z = 1)}. 
\end{align}
To establish \eqref{iv:att}, we use the context-specific restriction in \eqref{iv:csassumption}. Because there is no arrow from $Z$ to $Y$ in $\mathcal{G}$ in \autoref{fig:iv-DAG}, the FFRCISTG model implies $Y(z,a)=Y(a)$ for all $z,a\in\{0,1\}$. It holds that 
\begin{align*}
    E\left[Y(1) \mid A = 1 \right] - E\left[Y(0) \mid A = 1 \right]  = &E\left[Y(1) \mid A = 1, Z = 1 \right] - E\left[Y(0) \mid A = 1, Z = 1 \right] \\
    = &E\left[Y(1) \mid A(1) = 1, Z = 1 \right] - E\left[Y(0) \mid A(1) = 1, Z = 1 \right] \\
    = &E\left[Y(1) \mid A(1) = 1\right] - E\left[Y(0) \mid A(1) = 1 \right]. 
\end{align*}
The first equality holds because under one-sided noncompliance \eqref{iv:csassumption}, $A = 1$ implies $Z = 1$. The second equality holds by consistency. The third holds by randomization of $Z$. The first term is equal to 
\begin{align*}
    E\left[Y(1) \mid A(1) = 1 \right] = E\left[Y(1) \mid A(1) = 1, Z = 1 \right] = E[Y \mid A = 1, Z = 1], 
\end{align*}
where the first equality holds by randomization of $Z$, and the second by consistency. 

It holds that 
\begin{align*}
    E[Y \mid Z = 0] & = E[Y \mid Z = 0, A(0) = 0] \\
    & = E[Y(0) \mid Z = 0, A(0) = 0] \\
    & = E[Y(0) \mid Z = 0] \\
    & = E[Y(0)] \\
    & = E[Y(0) \mid A(1) = 1]P(A(1) = 1) + E[Y(0) \mid A(1) = 0]P(A(1) = 0) \\
    & = E[Y(0) \mid A(1) = 1]P(A(1) = 1) + E[Y \mid Z = 1, A = 0]P(A(1) = 0).
\end{align*}
The first and third equalities hold because $A(0) = 0$ almost surely. The second holds by consistency. The fourth holds because $Z$ is randomized, the fifth holds by the law of total expectation, and the sixth holds because $Z$ is randomized and by consistency. Hence
\begin{align*}
    E[Y(0) \mid A(1) = 1] = \frac{E[Y \mid Z = 0] - P(A(1) = 0)E[Y \mid Z = 1, A = 0]}{P(A(1) = 1)}. 
\end{align*}
By randomization of $Z$ and consistency $P(A(1) = a) = P(A = a \mid Z = 1)$ for $a \in \{0,1\}.$ Therefore 
\begin{align*}
    &E[Y(1) \mid A = 1] - E[Y(0) \mid A = 1] \\
    = \, &E[Y \mid Z = 1, A = 1] - \frac{E[Y \mid Z = 0] - P(A(1) = 0)E[Y \mid Z = 1, A = 0]}{P(A(1) = 1)} \\
    = \, &\frac{E[Y\mid Z = 1] - E[Y \mid Z = 0]}{P(A = 1 \mid Z = 1)}. 
\end{align*} 

\subsection{Encoding context-specific independencies among factual variables in CS SWIGs}
\label{app:csdag}

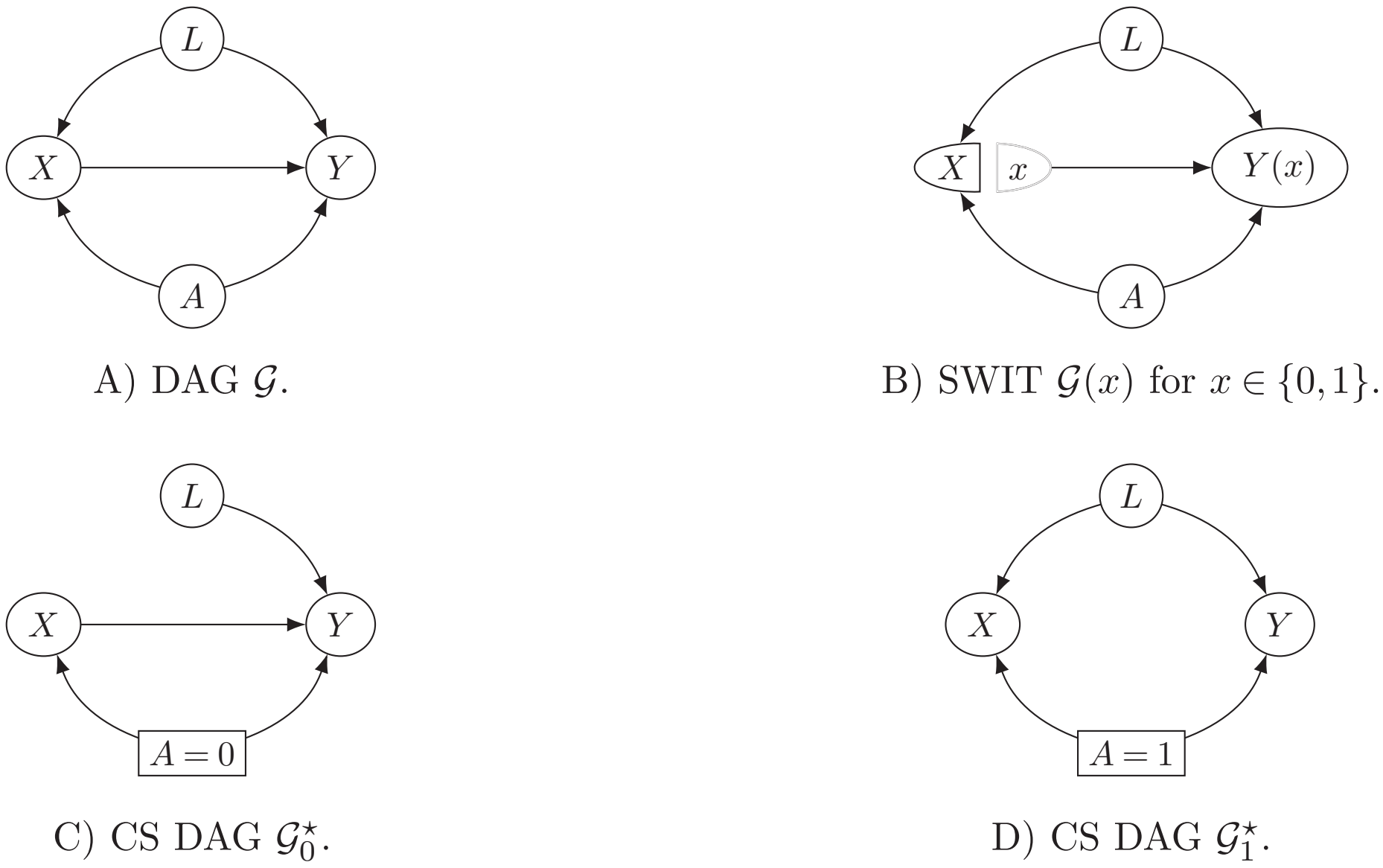
\begin{figure}[h]
\centering

\tikzset{
  line width=0.8pt,
  every node/.style={font=\small},
  ell/.style={
    draw,
    ellipse,
    fill=white,
    inner sep=3pt,
    outer sep=0pt
  },
  rect/.style={
    draw,
    rectangle,
    fill=white,
    inner sep=3pt,
    outer sep=0pt
  },
  swig vsplit={
    gap=5pt,
    inner line width right=0.3pt
  }
}

%%%%%%%%%%%%%%%%%%%%%%%%%%%%%%%%%%%%%%%%%%%%%%%%%%%%%%%%%%%%
%% Row 1
%%%%%%%%%%%%%%%%%%%%%%%%%%%%%%%%%%%%%%%%%%%%%%%%%%%%%%%%%%%%

\begin{subfigure}[t]{0.45\textwidth}
\centering
\begin{tikzpicture}[>=Latex, scale=0.88, transform shape]
\useasboundingbox (-1.9,-1.7) rectangle (1.9,1.7);

\node[ell] (L) at (0,1.3) {$L$};
\node[ell] (X) at (-1.5,0) {$X$};
\node[ell] (Y) at (1.5,0) {$Y$};
\node[ell] (A) at (0,-1.3) {$A$};

\draw[->] (L) to[bend right=25] (X);
\draw[->] (L) to[bend left=25] (Y);
\draw[->] (A) to[bend left=25] (X);
\draw[->] (A) to[bend right=25] (Y);
\draw[->] (X) -- (Y);

\end{tikzpicture}

\caption{DAG $\mathcal{G}$.}
\label{fig:simple-context-DAG}
\end{subfigure}
\hspace{0.04\textwidth}
\begin{subfigure}[t]{0.45\textwidth}
\centering
\begin{tikzpicture}[>=Latex, scale=0.88, transform shape]
\useasboundingbox (-2.1,-1.7) rectangle (2.1,1.7);

\node[ell] (L) at (0,1.3) {$L$};

\node[
  shape=swig vsplit,
  draw,
  fill=white,
  inner sep=3pt,
  outer sep=0pt
] (X) at (-1.5,0) {
  \nodepart{left}{$X$}
  \nodepart{right}{$x$}
};

\node[ell] (Y) at (1.5,0) {$Y(x)$};
\node[ell] (A) at (0,-1.3) {$A$};

\draw[->] (L) to[bend right=25] (X.120);
\draw[->] (L) to[bend left=25] (Y);
\draw[->] (A) to[bend left=25] (X.240);
\draw[->] (A) to[bend right=25] (Y);
\draw[->] (X) -- (Y);

\end{tikzpicture}

\caption{SWIT $\mathcal{G}(x)$ for $x\in\{0,1\}$.}
\label{fig:simple-context-SWIG}
\end{subfigure}

\vspace{0.4cm}

%%%%%%%%%%%%%%%%%%%%%%%%%%%%%%%%%%%%%%%%%%%%%%%%%%%%%%%%%%%%
%% Row 2
%%%%%%%%%%%%%%%%%%%%%%%%%%%%%%%%%%%%%%%%%%%%%%%%%%%%%%%%%%%%

\begin{subfigure}[t]{0.45\textwidth}
\centering
\begin{tikzpicture}[>=Latex, scale=0.88, transform shape]
\useasboundingbox (-1.9,-1.7) rectangle (1.9,1.7);

\node[ell] (L) at (0,1.3) {$L$};
\node[ell] (X) at (-1.5,0) {$X$};
\node[ell] (Y) at (1.5,0) {$Y$};
\node[rect] (A) at (0,-1.3) {$A=0$};

\draw[->] (L) to[bend left=25] (Y);
\draw[->] (A) to[bend left=25] (X);
\draw[->] (A) to[bend right=25] (Y);
\draw[->] (X) -- (Y);

\end{tikzpicture}

\caption{CS DAG $\mathcal{G}^\star_0$.}
\label{fig:simple-context-DAG-star0}
\end{subfigure}
\hspace{0.04\textwidth}
\begin{subfigure}[t]{0.45\textwidth}
\centering
\begin{tikzpicture}[>=Latex, scale=0.88, transform shape]
\useasboundingbox (-1.9,-1.7) rectangle (1.9,1.7);

\node[ell] (L) at (0,1.3) {$L$};
\node[ell] (X) at (-1.5,0) {$X$};
\node[ell] (Y) at (1.5,0) {$Y$};
\node[rect] (A) at (0,-1.3) {$A=1$};

\draw[->] (L) to[bend right=25] (X);
\draw[->] (L) to[bend left=25] (Y);
\draw[->] (A) to[bend left=25] (X);
\draw[->] (A) to[bend right=25] (Y);

\end{tikzpicture}

\caption{CS DAG $\mathcal{G}^\star_1$.}
\label{fig:simple-context-DAG-star1}
\end{subfigure}

\caption{
Graphical representation of CS DAGs.}
\label{fig:simple-context}

\end{figure}

We use an example from \textcite{tikka2019identifying} to demonstrate that CS SWIGs also can encode context-specific independencies among factual variables, as considered in their work. Suppose that the DAG $\mathcal{G}$ in \autoref{fig:simple-context-DAG} specifies the causal model, where $A$, $X$, and $Y$ are binary observed variables, and $L$ is a binary unobserved variable. Let $Y(x)$ denote the potential outcome under the intervention setting $X$ to $x$ for $x \in \{0,1\}$. Without further assumptions, $\mathcal{G}$ does not imply identification of the distribution of $Y(x)$, because $X$ and $Y$ are confounded by the unmeasured $L$ through the path $X \leftarrow L \rightarrow Y$. Consider the SWIT $\mathcal{G}(x)$ in \autoref{fig:simple-context-SWIG}, obtained from $\mathcal{G}$ by intervening to set $X$ to $x$ for $x\in\{0,1\}$. It holds that $X$ and $Y(x)$ are $d$-separated given $L$ and $A$, which implies $X \indep Y(x) \mid L,A$ for both $x\in\{0,1\}$. Hence, by standard arguments, it holds under consistency and positivity that 
\begin{align}
\label{eq:csdag-identification0}
\begin{split}
P(Y(x)=y)
={} \sum_{a,l \in \{0,1\}} P(Y=y\mid X=x,L=l,A=a)P(L=l\mid A=a)P(A=a). 
\end{split}
\end{align}
This does not establish identification because $L$ is unmeasured. Suppose further that the following context-specific independencies hold,
\begin{align}
\label{eq:csdag-assumption}
\begin{split}
X \indep L \mid A=0 \quad \text{and} \quad X \indep Y \mid A=1,L.
\end{split}
\end{align}
To encode these independencies, we remove the arrow $L\rightarrow X$ from $\mathcal{G}$ for $A=0$ and the arrow $X\rightarrow Y$ for $A=1$. By the FFRCISTG model with respect to $\mathcal{G}$ and \eqref{eq:csdag-assumption}, the joint distribution of $(L,A,X,Y)$ obeys the CS SWIG ordered local Markov property under the ordering $(L,A,X,Y)$ relative to the resulting graphs $\mathcal{G}^\star_0$ and $\mathcal{G}^\star_1$ in \autoref{fig:simple-context-DAG-star0} and \autoref{fig:simple-context-DAG-star1}, with contexts $\{A=0\}$ and $\{A=1\}$, respectively. Since these graphs represent only factual variables, we also refer to them as {\em CS DAGs}. From \eqref{eq:csdag-identification0}, it follows that
\begin{align}
\label{eq:csdag-identification}
\begin{split}
P(Y(x)=y)
={}& \sum_{l \in \{0,1\}} P(Y=y\mid X=x,L=l,A=0)P(L=l\mid X=x,A=0)P(A=0) \\
&+ \sum_{l \in \{0,1\}} P(Y=y\mid L=l,A=1)P(L=l\mid A=1)P(A=1) \\
={}& P(Y=y\mid X=x,A=0)P(A=0) + P(Y=y\mid A=1)P(A=1),
\end{split}
\end{align}
where the first equality follows from the context-specific independencies in \eqref{eq:csdag-assumption}, which can also be verified by $d$-separation in $\mathcal{G}^\star_0$ and $\mathcal{G}^\star_1$ using the CS global Markov property, and the second follows from the law of total probability. This establishes identification.

\eject

\printbibliography